\documentclass[11pt,a4paper]{article}

\usepackage[T1]{fontenc}
\usepackage{lmodern}
\usepackage{amsmath,amssymb,amsthm,mathtools}
\usepackage[margin=1in]{geometry}
\usepackage{microtype}
\usepackage[colorlinks=true,linkcolor=blue,citecolor=blue,urlcolor=blue]{hyperref}
\usepackage{aliascnt}
\usepackage[nameinlink,noabbrev,capitalise]{cleveref}

\newcommand{\dd}{\,\mathrm d}
\newtheorem{theorem}{Theorem}[section]
\newaliascnt{lemma}{theorem}
\newtheorem{lemma}[lemma]{Lemma}
\aliascntresetthe{lemma}
\newaliascnt{proposition}{theorem}
\newtheorem{proposition}[proposition]{Proposition}
\aliascntresetthe{proposition}
\newaliascnt{corollary}{theorem}
\newtheorem{corollary}[corollary]{Corollary}
\aliascntresetthe{corollary}
\theoremstyle{remark}
\newaliascnt{remark}{theorem}
\newtheorem{remark}[remark]{Remark}
\newtheorem*{remark*}{Remark}
\aliascntresetthe{remark}
\theoremstyle{definition}
\newtheorem*{definition*}{Definition}
\allowdisplaybreaks[2]

\title{Existence and Continuity of the Thermodynamic Limit for Anyons}
\author{Alireza Ataei \qquad S{\o}ren Fournais \qquad Jan Philip Solovej}
\date{\today}

\begin{document}
\maketitle

\begin{abstract}
\setlength{\emergencystretch}{1em}
We establish the canonical ground-state thermodynamic limit for
two-dimensional Abelian anyons, including both hard-core and ideal
point anyons. For positive hard-core radii, the result covers the
full open density range below close packing; for ideal anyons, it
holds at every positive density. The limit is independent of the
thermodynamic sequence and of the choice between Dirichlet and
Neumann outer boundary conditions. It is jointly continuous in the
density, hard-core radius, and statistics parameter, including at
zero core radius. The main ingredient is a norm-preserving magnetic
boundary deformation that compares Neumann and Dirichlet energies
in slightly different squares while preserving the hard-core
constraint. Its energy cost is controlled uniformly in the core
radius and statistics parameter. Combined with exact gauge removal
between disjoint boxes and elementary density correction, this
yields a unified proof. For ideal anyons in the unit square, we also
obtain a subquadratic estimate of the difference between the two
boundary energies, with exponent five thirds in the particle
number, and complementary finite-volume variational formulas for
the common thermodynamic coefficient.
\end{abstract}



\section{Introduction and main result}
\label{sec:introduction}

In two dimensions, quantum statistics is not restricted to the
 Bose--Fermi dichotomy. Abelian anyons interpolate continuously
 between bosons and fermions through a statistics-dependent exchange
 phase \cite{LeinaasMyrheim1977,Wilczek1982}. The fractional
 quantum Hall effect provides a physical realization of fractional
 statistics \cite{ArovasSchriefferWilczek1984,FeldmanHalperin2021},
 which has been probed experimentally through collisions and
 interferometry \cite{BartolomeiEtAl2020,NakamuraEtAl2020,RuelleEtAl2023}.
 Signatures of fractional charge have also been observed in a
 fractional Chern insulator \cite{LiEtAl2026}.

For $N\geq1$, we write
\[
 X=(x_1,\ldots,x_N)\in(\mathbb R^2)^N,
 \qquad x_j=(x_{j,1},x_{j,2})\in\mathbb R^2,
\]
for an $N$-particle configuration. Here $j$ labels a particle,
while $\nu\in\{1,2\}$ labels its Cartesian coordinates.
In the magnetic formulation, the wave function $\Psi(X)$ is
symmetric under permutations of the particle variables, and
the statistics is encoded by a singular many-body vector potential;
 see \cite{IengoLechner1992} for a review of this formulation.
 In units $\hbar^2/(2m)=1$, the covariant derivatives are
\begin{equation}
 D_j^\alpha=-i\nabla_{x_j}+\alpha A_j(X),\qquad
 A_j(X)=\sum_{k\ne j} A(x_j-x_k),\qquad
 A(x)=\frac{x^\perp}{|x|^2},\quad x^\perp=(-x_2,x_1),
 \label{eq:covariant}
\end{equation}
where $\alpha\in\mathbb R$ is the statistics parameter.
By the symmetry and period-two identities established in
\cref{lem:scaling-symmetry}, it suffices to consider
$\alpha\in[0,1]$, with the endpoints corresponding to
bosons and fermions, respectively. The $1/|x|$ singularity and
 long-range decay of $A$ distinguish this interaction from the
 usual scalar pair potentials.

The dilute bosonic and fermionic regimes are well understood.
Writing $\rho$ for the particle density, the two-dimensional dilute
Bose gas has, in our normalization, leading energy density
$4\pi\rho^2/|\log(\rho a_0^2)|$, where $a_0$ is the scattering length
\cite{Schick1971,LiebYngvason2001,FournaisEtAl2024,FournaisEtAl2024LowerBose}. The ideal spinless Fermi gas has energy density $2\pi\rho^2$;
 for repulsive interactions, the leading correction is governed by
 $p$-wave scattering
 \cite{LauritsenSeiringer2024,LauritsenSeiringerLower2024}.
 See also \cite{LiebSeiringerSolovej2005} for dilute spin-$\tfrac12$
 Fermi gases. For intermediate statistics, early studies addressed
 statistical mechanics, scattering, virial coefficients and
 ground-state energies
 \cite{ArovasEtAl1985,SuzukiEtAl1991,Minor1993,GidopoulosTheophilou1994,
 KorffLangSchrader1999,AmelinoCameliaBak1995,BergmanLozano1994}.
 Perturbative, Thomas--Fermi and Bogoliubov descriptions of
 many-anyon systems were developed in
 \cite{ChitraSen1992,LiBhaduriMurthy1992,Trugenberger1992a},
 while \cite{BakerCanrightMulaySundberg1993} provided an early
 rigorous treatment of the hard-core spectral problem.

Magnetic Hardy inequalities and local exclusion principles
 \cite{LundholmSolovej2013,LundholmSolovej2014} provide a basis
 for rigorous many-body energy estimates, complemented by
 constructions of correlated trial states \cite{Lundholm2017}.
 Related results for extended and non-Abelian anyons appear in
 \cite{LarsonLundholm2018,GirardotRougerieLT2023,LundholmQvarfordt2026}.
 For ideal anyons on the unit square, Lundholm and Seiringer
 \cite{LundholmSeiringer2018} established the quadratic energy
 scale for nonzero statistics, with uniform upper and lower bounds
 of order $\alpha N^2$ up to lower-order terms. Their exact gauge
 removal between disjoint boxes also yields the Dirichlet
 thermodynamic coefficient and its finite-volume infimum formula
 \cite[Lemma~3.1 and proof of Proposition~3.3]{LundholmSeiringer2018}.
 Identification with the Neumann coefficient requires a further
 argument; continuity in $\alpha$ was explicitly left open there.
 We refer to \cite{Lundholm2024} for a review.

Average-field and related approximations have a long history in the
 study of anyon fluids and superconductivity
 \cite{FetterHannaLaughlin1989,ChenEtAl1989,Trugenberger1992b,
 Westerberg1993}. In the almost-bosonic regime, where
 $\alpha=O(N^{-1})$, the average-field approximation for extended
 anyons was rigorously justified in
 \cite{LundholmRougerie2015,Girardot2020,Visconti2026}.
 The thermodynamic limit of the corresponding homogeneous
 functional was established in \cite{CorreggiLundholmRougerie2017}.
 Vortex patterns of the average-field theory were studied in
 \cite{CorreggiEtAl2019}.
 Further rigorous mean-field results include attractive anyon gases
 \cite{Nguyen2024} and the derivation of the time-dependent
 Chern--Simons--Schr\"odinger equation \cite{GirardotLee2024}.
 Stationary Chern--Simons--Schr\"odinger functionals incorporating
 short-range correlations have been derived within Hartree--Jastrow
 ans\"atze \cite{AtaeiGirardotLundholm2025,AtaeiEtAl2026};
 see \cite{JackiwPi1990,AtaeiLundholmNguyen2024} for related
 self-dual solutions and magnetic stability.

 On the fermionic side, a rigorous mean-field and semiclassical
 limit was established in \cite{GirardotRougerie2021}, and
 magnetic Thomas--Fermi theory for a fermionic Hartree model was
 developed in \cite{LevittLundholmRougerie2026}. Other effective
 descriptions of anyonic matter include density-functional models,
 superfluid excitations and crystallization
 \cite{HuEtAl2021,DuMehtaSon2021,KomargodskiEtAl2026}.
 A complementary finite-temperature description of dilute anyon
 gases based on fusion data is developed in
 \cite{NakajimaMehtaGoldman2026}. These scaling limits and effective
 descriptions are distinct from the fixed-statistics microscopic
 thermodynamic limit considered here.

\paragraph{The model.}
For $N\geq1$, $L>0$ and $a\geq0$, let
\[
 Q_L=(0,L)^2,\qquad
 \Omega_a(N,L)=\{X\in Q_L^N:|x_i-x_j|>a\text{ for }i\ne j\}.
\]
Thus $a$ represents the hard-core exclusion distance between
two particles, with $a=0$ corresponding to ideal point anyons.
We regard wave functions as symmetric functions on $Q_L^N$,
 extended by zero on the excluded region when $a>0$.
 The kinetic form associated with \eqref{eq:covariant} is
\begin{equation}
 q_\alpha[\Psi]=\sum_{j=1}^N
 \int_{Q_L^N}|D_j^\alpha\Psi|^2\,\dd X
 \label{eq:form}
\end{equation}
where derivatives are understood away from particle coincidences.
 The integration square is implicit in $q_\alpha$; the radius $a$
 and boundary condition enter only through the form domain.
 For $a>0$, Dirichlet conditions are
 imposed on the hard-core collision boundary in both realizations.
 At the outer boundary we impose either Dirichlet or Neumann
 conditions, denoted by $\mathcal B\in\{\mathcal D,\mathcal N\}$. When $a=0$,
 we use the standard ideal-anyon magnetic form domains, with no
 additional collision trace condition. The precise domains are
 specified in \cref{sec:forms}. Let
 $E^{\mathcal B}_{a,\alpha}(N,L)$ denote the corresponding ground-state
 energy.

\begin{theorem}[Thermodynamic limit and continuity]\label{thm:main}
Let $a\geq0$, $\alpha\in\mathbb R$ and $\rho>0$ satisfy
\begin{equation}
 \rho a^2<\frac{2}{\sqrt3}.
 \label{eq:density-range}
\end{equation}
Then the finite thermodynamic limit
\begin{equation}
 e_{a,\alpha}(\rho)=
 \lim_{\substack{L\to\infty\\N/L^2\to\rho}}
 \frac{E^{\mathcal B}_{a,\alpha}(N,L)}{L^2},
 \qquad \mathcal B\in\{\mathcal D,\mathcal N\},
 \label{eq:main-limit}
\end{equation}
exists and is independent of the sequence and of $\mathcal B$.
 The function $(a,\alpha,\rho)\mapsto e_{a,\alpha}(\rho)$ is
 jointly continuous throughout this parameter range, nondecreasing
 in $a$ and in $\rho$, and even and period-two in $\alpha$.

More generally, if $a_k\geq0$, $a_k\to a$, $L_k\to\infty$ and
 $N_k/L_k^2\to\rho$, then
\begin{equation}
 \lim_{k\to\infty}\frac{E^{\mathcal B}_{a_k,\alpha_k}(N_k,L_k)}{L_k^2}
 =e_{a,\alpha}(\rho)
 \qquad\text{whenever }\alpha_k\to\alpha.
 \label{eq:main-varying}
\end{equation}
 In particular, along every such sequence of radii, lengths, and
 particle numbers,
\begin{equation}
 \sup_{\substack{\alpha\in\mathbb R\\
                  \mathcal B\in\{\mathcal D,\mathcal N\}}}
 \left|\frac{E^{\mathcal B}_{a_k,\alpha}(N_k,L_k)}{L_k^2}
             -e_{a,\alpha}(\rho)\right|\longrightarrow0.
 \label{eq:uniform-thermo}
\end{equation}
\end{theorem}

For $a=0$ condition \eqref{eq:density-range} imposes no upper
 density restriction. For $a>0$ it is the full open range below
 close packing: periodic repetition of a configuration with
 period $L+a$ gives a disk packing of radius $a/2$, and Thue's
 bound \cite{ChangWang2010} implies
 $N/(L+a)^2\leq2/(\sqrt3 a^2)$. Triangular lattices with spacing
 $s>a$ attain densities approaching $2/(\sqrt3 a^2)$ as
 $s\downarrow a$. We do not include the close-packing endpoint.

\begin{remark}[Scaling]\label{rem:thermodynamic-scaling}
The finite-volume scaling identity \eqref{eq:scaling-symmetry}
 implies, for all admissible parameters,
\begin{equation}
 e_{a,\alpha}(\rho)=\rho^2e_{a\sqrt\rho,\alpha}(1).
 \label{eq:thermodynamic-scaling}
\end{equation}
Thus, apart from the factor $\rho^2$, the energy depends only on
 $\alpha$ and the dimensionless hard-core parameter $\rho a^2$.
 In particular, setting $c(\alpha)=e_{0,\alpha}(1)$ gives
 $e_{0,\alpha}(\rho)=\rho^2c(\alpha)$. Joint continuity and
 monotonicity in $a$ yield, for every fixed $\rho>0$,
\begin{equation}
 e_{a,\alpha}(\rho)\downarrow\rho^2c(\alpha)
 \quad\text{as }a\downarrow0,
 \qquad\text{uniformly in }\alpha\in\mathbb R.
 \label{eq:uniform-core-limit}
\end{equation}
Uniformity follows from continuity on compact parameter sets and
 periodicity. In \cref{cor:ideal}, we characterize $c(\alpha)$ as
 the infimum of normalized finite-particle Dirichlet energies and
 the supremum of their Neumann convex-envelope counterparts. We also
 quantify the difference between the two ideal-anyon boundary energies.
\end{remark}

The existence of thermodynamic limits for systems with scalar
 interactions has a long history in mathematical statistical
 mechanics \cite{Fisher1964,Ruelle1969}. For Coulomb matter,
 see \cite{LiebLebowitz1972,HainzlLewinSolovej2009} on the existence
 of the limit and \cite{HaslerSolovej2006} on its independence of
 boundary conditions. In the present problem, the statistical
 interaction enters through the kinetic form rather than a scalar
 potential. The principal analytical result is a common boundary
 comparison
\begin{equation}
 E^{\mathcal D}_{a,\alpha}(N,L+2h)
 \leq E^{\mathcal N}_{a,\alpha}(N,L)+CNh^{-2},
 \qquad 0<h\leq L/4,\quad a\geq0.
 \label{eq:intro-boundary}
\end{equation}
The disjoint-box gauge removal in \cite{LundholmSeiringer2018}
 decouples different boxes but, in a lower bound, yields local
 Neumann energies. Standard overlapping localization does not
 immediately provide the missing Dirichlet comparison: an exterior
 particle may lie inside an interior localization region and carry
 a nontrivial statistical holonomy. We explain this obstruction
 after \cref{prop:boundary}. Our new ingredient is instead a
 deformation of the entire configuration, with a Jacobian weight
 imposing Dirichlet vanishing and an exact gauge correction preserving
 the statistical connection. The inverse coordinate map expands pair
 distances, so the construction is valid also for positive hard-core
 radii. Equation \eqref{eq:intro-boundary}, together with disjoint-box
gauge removal and elementary density correction, gives a unified
proof of the thermodynamic limit without resorting to a
convex-envelope construction.

\Cref{sec:forms} establishes the form-domain properties, finite-volume
symmetries and continuity in the statistics parameter.
\Cref{sec:boundary} contains the three ingredients of the thermodynamic
argument: the magnetic boundary deformation (\cref{prop:boundary}),
box decoupling (\cref{lem:boxes}) and density correction
(\cref{lem:correction}). The proof of \cref{thm:main} is given in
\cref{sec:proof-main}; \cref{sec:consequences} then derives the
finite-volume characterizations and convergence rates for ideal anyons.

\section{Form domains and finite-volume estimates}
\label{sec:forms}

\subsection{Form domains for ideal and hard-core anyons}
For $N\geq1$, the coincidence set is
\[
 \Delta_N=\{X=(x_1,\ldots,x_N)\in\mathbb R^{2N}:
                  x_i=x_j\text{ for some }i<j\},
 \qquad \Delta_1=\varnothing.
\]
For a permutation-invariant open set $U\subset\mathbb R^{2N}$,
the subscript $\mathrm{sym}$ denotes the permutation-symmetric
subspace. In particular,
\[
 H^1_{\mathrm{sym}}(U)=H^1(U)\cap L^2_{\mathrm{sym}}(U),\qquad
 H^1_{0,\mathrm{sym}}(U)=H^1_0(U)\cap L^2_{\mathrm{sym}}(U).
\]

We first define the form domains for ideal anyons ($a=0$).
The Neumann form domain is
\begin{equation}
 \mathcal Q^{\mathcal N}_{0,\alpha}(N,L)=
 \{\Psi\in L^2_{\mathrm{sym}}(Q_L^N):
 D_j^\alpha\Psi\in L^2(Q_L^N;\mathbb C^2),\ 1\leq j\leq N\},
 \label{eq:neumann-domain}
\end{equation}
where the covariant derivatives are understood distributionally
on $Q_L^N\setminus\Delta_N$. There is no outer trace restriction.
For the Dirichlet form domain we use the test space
\[
 \mathcal C^{\mathcal D}(N,L)
 =C_c^\infty(Q_L^N\setminus\Delta_N)\cap L^2_{\mathrm{sym}}(Q_L^N),
\]
and define $\mathcal Q^{\mathcal D}_{0,\alpha}(N,L)$ as its closure
in the form norm $(\|\Psi\|_2^2+q_\alpha[\Psi])^{1/2}$.
For the Neumann problem, let $\mathcal C^{\mathcal N}(N,L)$ consist
of symmetric functions smooth on a neighbourhood of
$\overline{Q_L^N}$ and vanishing in a neighbourhood of
$\Delta_N\cap\overline{Q_L^N}$, restricted to $Q_L^N$.
Both test spaces are independent of $\alpha$. A form core is a
subspace dense in the corresponding form norm.
Thus $\mathcal C^{\mathcal D}(N,L)$ is a Dirichlet form core by
definition; density of $\mathcal C^{\mathcal N}(N,L)$ in the
Neumann form domain is proved below.

The Neumann form \eqref{eq:form} is closed: if the functions and their covariant
derivatives converge in $L^2$, testing against smooth compactly
supported functions off $\Delta_N$ identifies the derivative
limits with the covariant derivatives of the limiting function.
The Dirichlet form is closed by its definition as a form-norm
closure in the Neumann form domain.

For all $a\geq0$ and $\mathcal B\in\{\mathcal D,\mathcal N\}$, set
\begin{equation}
 \mathcal Q^{\mathcal B}_{a,\alpha}(N,L)=
 \{\Psi\in\mathcal Q^{\mathcal B}_{0,\alpha}(N,L):
 \Psi=0\text{ a.e. on }Q_L^N\setminus\Omega_a(N,L)\}.
 \label{eq:common-domain}
\end{equation}
The condition at $a=0$ is vacuous since $\Delta_N$ is a null set.
For $a>0$, the support condition defines a form-norm closed
subspace of the ideal domain and hence a closed form on
$L^2_{\mathrm{sym}}(\Omega_a(N,L))$, identified by zero extension
with a subspace of $L^2_{\mathrm{sym}}(Q_L^N)$.
The energy $E^{\mathcal B}_{a,\alpha}(N,L)$ is the infimum of
$q_\alpha$ over normalized elements of
$\mathcal Q^{\mathcal B}_{a,\alpha}(N,L)$, with value $+\infty$
when no such element exists.

For $a>0$, let $\Gamma_a$ denote the regular collision boundary
inside $Q_L^N$, explicitly
\[
 \Gamma_a=
 \bigcup_{i<j}
 \left\{X\in Q_L^N:
 \begin{array}{l}
 |x_i-x_j|=a,\\
 |x_k-x_l|>a\text{ for all }k<l,\ (k,l)\ne(i,j)
 \end{array}
 \right\}.
\]
Thus $\Gamma_a$ consists of configurations at which exactly one pair
is at the hard-core distance and all other pair distances are larger
than $a$. Each such face is locally smooth, and traces on $\Gamma_a$
are understood locally on these faces. Simultaneous contacts and
intersections with the outer boundary are treated through the
Sobolev space and zero-extension conditions below.

The following lemma identifies the form domains and clarifies
their dependence on the statistics parameter. In particular,
it distinguishes the form cores for ideal anyons from the
Sobolev realizations of the hard-core constraints.

\begin{lemma}[Form cores and boundary conditions]\label{lem:domains}
For $a=0$ and every $\alpha\in\mathbb R$,
$\mathcal C^{\mathcal N}(N,L)$ is a form core for
$\mathcal Q^{\mathcal N}_{0,\alpha}(N,L)$. Moreover,
\[
 \mathcal Q^{\mathcal D}_{0,\alpha}(N,L)
 =\{\Psi\in\mathcal Q^{\mathcal N}_{0,\alpha}(N,L):
       \Psi\text{ has zero outer trace away from }\Delta_N\}.
\]
Here the outer trace is the local Sobolev trace on the outer faces
of $Q_L^N$ off the coincidence set.

For $a>0$, the domains in \eqref{eq:common-domain} are identified,
by restriction to $\Omega_a(N,L)$ and zero extension back to
$Q_L^N$, with
\[
 \begin{aligned}
 \mathcal Q^{\mathcal D}_{a,\alpha}(N,L)&\simeq
 H^1_{0,\mathrm{sym}}(\Omega_a(N,L)),\\
 \mathcal Q^{\mathcal N}_{a,\alpha}(N,L)&\simeq
 \{\Psi\in H^1_{\mathrm{sym}}(\Omega_a(N,L)):
       \Psi|_{\Gamma_a}=0\}.
 \end{aligned}
\]
In particular, these domains are independent of $\alpha$ for $a>0$.
The identifications preserve the $L^2$ norm and magnetic energy.
\end{lemma}

\begin{proof}
\emph{Step 1: bounded approximation in the ideal Neumann domain.}
Let $\Psi\in\mathcal Q^{\mathcal N}_{0,\alpha}(N,L)$.
Away from $\Delta_N$, the magnetic coefficients are locally bounded,
so $\Psi$ is locally in $H^1$. Write $\Psi=r\omega$, where
$r=|\Psi|$ and $|\omega|=1$ wherever $r>0$. The polar decomposition
of the covariant derivative is
\[
 D_j^\alpha\Psi=\omega(J_j-i\nabla_j r),\qquad
 J_j=\operatorname{Re}(\overline\omega D_j^\alpha\Psi).
\]
The derivatives vanish almost everywhere on $\{r=0\}$, where we
set all terms in this decomposition to zero. For $M>0$, define the
bounded truncation
\[
 r_M=\min(r,M),\qquad \Psi_M=r_M\omega.
\]
The Sobolev chain rule gives
\[
 D_j^\alpha\Psi_M
 =\omega\big((r_M/r)J_j-i\nabla_jr_M\big),
\]
where the ratio is set to zero at $r=0$. Since $J_j$ and
$\nabla_jr$ are real vectors, we have
\[
 \begin{aligned}
 |D_j^\alpha(\Psi_M-\Psi)|^2
 &=\big|(r_M/r-1)J_j\big|^2+|\nabla_j(r_M-r)|^2\\
 &\leq\mathbf 1_{\{r>M\}}|D_j^\alpha\Psi|^2.
 \end{aligned}
\]
Consequently,
\[
 \|\Psi_M-\Psi\|_2^2+q_\alpha[\Psi_M-\Psi]\longrightarrow0
 \qquad(M\to\infty)
\]
by dominated convergence. The truncation also preserves zero local
outer traces, since it is a Lipschitz function of $\Psi$ sending
zero to zero.

\emph{Step 2: removing the coincidence set and identifying the ideal
Dirichlet domain.}
For $0<\varepsilon<1/2$, choose a smooth radial cutoff
$0\leq\theta_\varepsilon\leq1$, equal to zero on
$[0,\varepsilon^2]$ and one on $[\varepsilon,\infty)$, with
$|\theta_\varepsilon'(r)|\leq C/(r|\log\varepsilon|)$ in between.
Define
\[
 \chi_\varepsilon(X)=
 \prod_{i<j}\theta_\varepsilon(|x_i-x_j|).
\]
This is symmetric and vanishes near $\Delta_N$. The product rule,
followed by integration in each pair relative coordinate, gives
\begin{equation}
 \int_{Q_L^N}|\nabla_X\chi_\varepsilon|^2\,\dd X
 \leq\frac{C_{N,L}}{|\log\varepsilon|^2}
       \int_{\varepsilon^2}^{\varepsilon}\frac{\dd r}{r}
 =\frac{C_{N,L}}{|\log\varepsilon|}.
 \label{eq:log-cutoff}
\end{equation}
At fixed $M$, since $|\Psi_M|\leq M$,
\[
 D_j^\alpha(\chi_\varepsilon\Psi_M-\Psi_M)
 =(\chi_\varepsilon-1)D_j^\alpha\Psi_M
    -i(\nabla_j\chi_\varepsilon)\Psi_M.
\]
Using $|u+v|^2\leq2|u|^2+2|v|^2$ and
\eqref{eq:log-cutoff}, we obtain
\[
 \begin{aligned}
 q_\alpha[\chi_\varepsilon\Psi_M-\Psi_M]
 &\leq 2\sum_j\|(\chi_\varepsilon-1)D_j^\alpha\Psi_M\|_2^2
       +2M^2\int_{Q_L^N}|\nabla_X\chi_\varepsilon|^2\,\dd X\\
 &\leq 2\sum_j\|(\chi_\varepsilon-1)D_j^\alpha\Psi_M\|_2^2
       +\frac{2C_{N,L}M^2}{|\log\varepsilon|}
 \longrightarrow0.
 \end{aligned}
\]
The $L^2$ difference also tends to zero by dominated convergence,
as $\chi_\varepsilon\to1$ almost everywhere. Thus at fixed $M$,
$\chi_\varepsilon\Psi_M\to\Psi_M$ in form norm as
$\varepsilon\downarrow0$.

For fixed $M,\varepsilon$, the function $\chi_\varepsilon\Psi_M$
belongs to $H^1_{\mathrm{sym}}(Q_L^N)$ because the magnetic coefficients
are bounded on its support. Approximate it in $H^1$ by functions
smooth on a neighbourhood of the closed cube, averaged over
particle permutations. Multiplying the approximations by a fixed
smooth symmetric collision cutoff equal to one on the support of
$\chi_\varepsilon\Psi_M$ keeps them away from $\Delta_N$.
On this support, $H^1$ convergence implies form-norm convergence
because $A_j$ is bounded there. The resulting approximations belong
to $\mathcal C^{\mathcal N}(N,L)$. Combining this approximation with
the preceding limits, first $\varepsilon\downarrow0$ and then
$M\to\infty$, proves the Neumann core assertion.

If $\Psi$ has zero outer trace away from $\Delta_N$, the truncated
and cutoff function $\chi_\varepsilon\Psi_M$ has zero trace on every
outer face and belongs to $H^1_{0,\mathrm{sym}}(Q_L^N)$. We can
therefore use smooth compactly supported approximations in the
same argument, obtaining form-norm approximation by elements of
$\mathcal C^{\mathcal D}(N,L)$. Hence
$\Psi\in\mathcal Q^{\mathcal D}_{0,\alpha}(N,L)$.

Conversely, convergence in form norm of elements of
$\mathcal C^{\mathcal D}(N,L)$ implies local $H^1$ convergence
up to the outer faces away from $\Delta_N$, after applying a cutoff
supported away from $\Delta_N$. Their zero outer traces therefore
pass to the limit by continuity of the trace map. This proves the
ideal Dirichlet characterization.

\emph{Step 3: positive hard core and the Neumann domain.}
On $\Omega_a(N,L)$, $a>0$, we have
$|A_j|\leq(N-1)/a$. Thus the form norm is equivalent to the $H^1$
norm there, for each fixed $\alpha$.

First let $\Psi\in H^1_{\mathrm{sym}}(\Omega_a(N,L))$ have zero trace
on $\Gamma_a$, and denote its zero extension to $Q_L^N$ by
$\widetilde\Psi$. We show that $\widetilde\Psi\in H^1(Q_L^N)$.
Along almost every Cartesian coordinate line, the collision
constraints exclude finitely many intervals. Each interior
endpoint of an allowed interval belongs to a regular collision face
transverse to the line. To see the exceptional sets, the gradients
of any two distinct pair constraints $|x_i-x_j|^2-a^2$ are linearly
independent at a common contact point. Hence simultaneous contacts
have codimension at least two. Tangencies to a sliced coordinate
in a pair impose both the contact equation and equality of that
coordinate of the two particles, again of codimension two.
Their projections onto the remaining coordinates are null sets.
For constraints independent of the sliced coordinate, equality
also occurs on a null set of lines.

By the Sobolev slicing and trace theorems in the local graph
coordinates of the transverse faces, the restrictions of $\Psi$
to almost every allowed interval are $H^1$ functions with zero
trace at the interior collision endpoints. Extension by zero
across these endpoints thus introduces no boundary derivative.
Applying the one-dimensional zero-extension identity on the
slices and integrating over the remaining coordinates gives
\[
 \partial_\ell\widetilde\Psi
 =\mathbf 1_{\Omega_a(N,L)}\partial_\ell\Psi
 \quad\text{in }L^2(Q_L^N),\qquad \ell=1,\ldots,2N.
\]
Since $A_j$ is bounded on the support of $\widetilde\Psi$,
we obtain $\widetilde\Psi\in\mathcal Q^{\mathcal N}_{a,\alpha}(N,L)$.

Conversely, let $\Psi\in\mathcal Q^{\mathcal N}_{a,\alpha}(N,L)$.
It vanishes near $\Delta_N$ and $A_j\Psi\in L^2(Q_L^N;\mathbb C^2)$.
The identity $-i\nabla_j\Psi=D_j^\alpha\Psi-\alpha A_j\Psi$
away from $\Delta_N$, together with the vanishing near
$\Delta_N$, gives $\Psi\in H^1_{\mathrm{sym}}(Q_L^N)$.
On each regular collision face, the two traces of this $H^1$
function agree; its trace from the excluded side is zero.
Thus its restriction to $\Omega_a(N,L)$ has zero trace on
$\Gamma_a$. This proves the Neumann identification.

\emph{Step 4: positive hard core and the Dirichlet domain.}
Zero extension of symmetric smooth compactly supported functions
in $\Omega_a(N,L)$ and passage to the $H^1$ closure give the inclusion of
$H^1_{0,\mathrm{sym}}(\Omega_a(N,L))$ into the common Dirichlet
domain \eqref{eq:common-domain}.

For the converse, a function $\Psi$ in the common Dirichlet domain
belongs to $H^1_{\mathrm{sym}}(Q_L^N)$ by Step 3 and has zero outer
trace by Step 2 and its vanishing near $\Delta_N$. Hence
$\Psi\in H^1_{0,\mathrm{sym}}(Q_L^N)$. Let $\widetilde\Psi$ denote
its zero extension to $\mathbb R^{2N}$. To approximate $\Psi$ by
functions supported strictly inside $\Omega_a(N,L)$, we must
control the cost of cutting off the hard-core boundary.

For a fixed pair $i<j$, use the coordinates
\[
 z=\tfrac12(x_i+x_j),\qquad x_i-x_j=r\omega,\quad
 r>0,\quad\omega\in\mathbb S^1.
\]
The volume element in $x_i,x_j$ is $\dd z\,r\,\dd r\,\dd\omega$.
With $z,\omega$ and all other particle coordinates fixed,
$\widetilde\Psi$ vanishes for $r\leq a$. Its radial restriction has
zero trace at $r=a$ for almost every choice of these variables.
For $0<\varepsilon_0\leq a$, the one-dimensional Hardy inequality
and $a\leq r\leq2a$ on $(a,a+\varepsilon_0)$ give
\[
 \begin{aligned}
 \int_a^{a+\varepsilon_0}
       \frac{|\widetilde\Psi|^2}{(r-a)^2}\,r\,\dd r
 &\leq 2a\int_a^{a+\varepsilon_0}
       \frac{|\widetilde\Psi|^2}{(r-a)^2}\,\dd r\\
 &\leq 8a\int_a^{a+\varepsilon_0}
       |\partial_r\widetilde\Psi|^2\,\dd r\\
 &\leq 8\int_a^{a+\varepsilon_0}
       |\partial_r\widetilde\Psi|^2\,r\,\dd r .
 \end{aligned}
\]
Since
\[
 \partial_r\widetilde\Psi
 =\tfrac12\omega\cdot(\nabla_i-\nabla_j)\widetilde\Psi,\qquad
 |\partial_r\widetilde\Psi|^2
 \leq\tfrac12(|\nabla_i\widetilde\Psi|^2+
               |\nabla_j\widetilde\Psi|^2),
\]
integration over the remaining coordinates yields the finite bound
\begin{equation}
 \int_{\{a<|x_i-x_j|<a+\varepsilon_0\}}
 \frac{|\widetilde\Psi|^2}{(|x_i-x_j|-a)^2}\,\dd X
 \leq 4\int_{\mathbb R^{2N}}
       (|\nabla_i\widetilde\Psi|^2+
        |\nabla_j\widetilde\Psi|^2)\,\dd X<\infty.
 \label{eq:hard-core-hardy}
\end{equation}
Choose smooth pair cutoffs equal to zero for $r\leq a+\varepsilon$
and one for $r\geq a+2\varepsilon$, with derivative bounded by
$C/\varepsilon$, and let $\zeta_\varepsilon$ be their product.
For $2\varepsilon<\varepsilon_0$,
\[
 \|\Psi\nabla_X\zeta_\varepsilon\|_2^2
 \leq C_N\sum_{i<j}\int_{\{a+\varepsilon<|x_i-x_j|<a+2\varepsilon\}}
 \frac{|\widetilde\Psi|^2}{(|x_i-x_j|-a)^2}\,\dd X
 \longrightarrow0
\]
by integrability in \eqref{eq:hard-core-hardy}. Also
$(1-\zeta_\varepsilon)\Psi\to0$ and
$(1-\zeta_\varepsilon)\nabla_X\Psi\to0$ in $L^2$ by dominated
convergence. Hence $\zeta_\varepsilon\Psi\to\Psi$ in
$H^1_0(Q_L^N)$. At fixed $\varepsilon$, smooth compactly supported
approximation in $Q_L^N$ followed by a fixed pair cutoff equal to
one on the support of $\zeta_\varepsilon\Psi$ gives approximation
in $C_c^\infty(\Omega_a(N,L))\cap L^2_{\mathrm{sym}}$.
This proves the Dirichlet identification. All these restrictions
and zero extensions preserve magnetic energy and the $L^2$ norm,
since the function and its derivatives vanish almost everywhere
in the excluded region.
\end{proof}

By the diamagnetic inequality on $\mathcal C^{\mathcal N}(N,L)$
and passage to the form limit (using
$\big||\Psi_k|-|\Psi|\big|\leq|\Psi_k-\Psi|$), every function in
any of the domains \eqref{eq:common-domain} satisfies
\begin{equation}
 |\Psi|\in H^1(Q_L^N),\qquad
 \int_{Q_L^N}|\nabla_X|\Psi||^2\,\dd X\leq q_\alpha[\Psi].
 \label{eq:diamagnetic}
\end{equation}

The Neumann core $\mathcal C^{\mathcal N}(N,L)$ also identifies
our bounded ideal realization with that in
\cite{LundholmSeiringer2018}: restrictions of global magnetic-domain
functions belong to \eqref{eq:neumann-domain}, and every function in
$\mathcal C^{\mathcal N}(N,L)$ extends to a compactly supported smooth
symmetric function away from the coincidence set. One uses its
smooth extension across the cube and multiplies by symmetric
exterior and collision cutoffs. Density in form norm then gives
the identification. The corresponding Dirichlet identification
follows by zero extension of $\mathcal C^{\mathcal D}(N,L)$.
See also the full-space magnetic-domain result
\cite[Theorem~5]{LundholmSolovej2014}.

\subsection{Scaling, symmetries and monotonicity}

\begin{lemma}[Finite-volume scaling, symmetries and monotonicity]\label{lem:scaling-symmetry}
Let $a\geq0$, $N\geq1$, $L>0$, $\alpha\in\mathbb R$ and
$\mathcal B\in\{\mathcal D,\mathcal N\}$. Then
\begin{equation}
 \begin{aligned}
 E^{\mathcal B}_{a,\alpha}(N,L)&=L^{-2}E^{\mathcal B}_{a/L,\alpha}(N,1),\\
 E^{\mathcal B}_{a,\alpha+2}(N,L)&=E^{\mathcal B}_{a,-\alpha}(N,L)
 =E^{\mathcal B}_{a,\alpha}(N,L).
 \end{aligned}
 \label{eq:scaling-symmetry}
\end{equation}
Moreover, the map $a\mapsto E^{\mathcal B}_{a,\alpha}(N,L)$ is
nondecreasing; combining this monotonicity with the scaling identity yields
\begin{equation}
 E^{\mathcal B}_{a,\alpha}(N,B)
 \leq (b/B)^2 E^{\mathcal B}_{a,\alpha}(N,b),
 \qquad 0<b\leq B.
 \label{eq:dilation-monotonicity}
\end{equation}
\end{lemma}

\begin{proof}
For the scaling identity, dilation from the unit square to $Q_L$
is given by $\Psi_L(X)=L^{-N}\Psi(X/L)$. Changing variables, and
using $A(Lx)=L^{-1}A(x)$, gives
\[
 \|\Psi_L\|_2=\|\Psi\|_2,\qquad
 D_j^\alpha\Psi_L(X)=L^{-N-1}(D_j^\alpha\Psi)(X/L),
 \qquad q_\alpha[\Psi_L]=L^{-2}q_\alpha[\Psi].
\]
The dilation maps $\Omega_{a/L}(N,1)$ onto $\Omega_a(N,L)$ and
preserves the respective outer boundary conditions. It therefore
identifies the corresponding form domains by
\eqref{eq:common-domain} and \cref{lem:domains}. Taking infima
gives the first identity.

For periodicity, identify $\mathbb R^2$ with $\mathbb C$ and let
\[
 U_N(X)=\prod_{i<j}\frac{z_i-z_j}{|z_i-z_j|}.
\]
This function has modulus one, is antisymmetric and satisfies
$-iU_N^{-1}\nabla_jU_N=A_j$ away from $\Delta_N$. Consequently,
\[
 D_j^\alpha(U_N^2\Psi)=U_N^2 D_j^{\alpha+2}\Psi.
\]
Multiplication by $U_N^2$ is thus a unitary map from the
$(\alpha+2)$-form domain to the $\alpha$-form domain: it preserves
permutation symmetry, smooth test spaces and the support
condition in \eqref{eq:common-domain}, with inverse multiplication
by $U_N^{-2}$. The distributional identity gives the same
conclusion for the whole Neumann form domain; the form-core
definition gives it for the Dirichlet domain.
Complex conjugation interchanges $\alpha$ and $-\alpha$, since
$D_j^{-\alpha}\overline\Psi=-\overline{D_j^\alpha\Psi}$.
Both operations preserve norm and energy and prove the second
identity. The analogous identity
$D_j^0(U_N\Psi)=U_ND_j^1\Psi$ identifies the $\alpha=1$ model
with spinless fermions: multiplication by $U_N$ changes the
permutation symmetry from symmetric to antisymmetric. The
approximation and trace arguments of \cref{lem:domains} also apply
in the antisymmetric subspace, where at $\alpha=0$ they give the
ordinary Sobolev form domains with the respective boundary conditions.

Finally, for $a'\geq a$, \eqref{eq:common-domain} implies
$\mathcal Q^{\mathcal B}_{a',\alpha}(N,L)\subseteq
\mathcal Q^{\mathcal B}_{a,\alpha}(N,L)$, so monotonicity in $a$
follows from the variational principle. Taking $a'=aB/b\geq a$
and using the scaling identity yields \eqref{eq:dilation-monotonicity}:
\[
 E^{\mathcal B}_{a,\alpha}(N,B)
 \leq E^{\mathcal B}_{aB/b,\alpha}(N,B)
 =(b/B)^2 E^{\mathcal B}_{a,\alpha}(N,b).
\]
\end{proof}

\subsection{Finite-particle continuity}

\begin{lemma}[Continuity in the statistics parameter]\label{lem:finite-continuity}
Fix $N,L,a$ with $\Omega_a(N,L)\ne\varnothing$. Then
$\alpha\mapsto E^{\mathcal B}_{a,\alpha}(N,L)$ is continuous for
$\mathcal B\in\{\mathcal D,\mathcal N\}$.
\end{lemma}
\begin{proof}
\emph{Positive hard-core radius.}
For $a>0$, the form domain is independent of $\alpha$ by
\cref{lem:domains}, and $|A_j|\leq(N-1)/a$ on the allowed
configuration space. For normalized $\Psi$ in this domain,
the triangle inequality gives
\[
 \left|\sqrt{q_\alpha[\Psi]}-\sqrt{q_\beta[\Psi]}\right|
 \leq|\alpha-\beta|\left(\sum_j\|A_j\Psi\|_2^2\right)^{1/2}
 \leq\frac{\sqrt N(N-1)}a|\alpha-\beta|.
\]
Taking the infima over the common domain proves continuity of the
square root of the energy, hence of the energy itself.

\emph{Ideal anyons: upper semicontinuity.}
Let $a=0$. The case $N=1$ is immediate since there is no statistical
interaction. For $N\geq2$, the spaces
$\mathcal C^{\mathcal D}(N,L)$ and $\mathcal C^{\mathcal N}(N,L)$
are form cores for their respective ideal domains by definition
and \cref{lem:domains}. They do not depend on $\alpha$.
For any normalized $\Psi\in\mathcal C^{\mathcal B}(N,L)$ and
$\alpha_k\to\alpha$, the vector potentials are bounded on its
support, so
\[
 \limsup_{k\to\infty}E^{\mathcal B}_{0,\alpha_k}(N,L)
 \leq\lim_{k\to\infty}q_{\alpha_k}[\Psi]=q_\alpha[\Psi].
\]
Taking the infimum over the normalized core functions yields
upper semicontinuity.

\emph{Ideal anyons: lower semicontinuity.}
Pass to a subsequence realizing the liminf of the energies and
choose normalized
$\Psi_k\in\mathcal Q^{\mathcal B}_{0,\alpha_k}(N,L)$ with
\[
 E^{\mathcal B}_{0,\alpha_k}(N,L)
 \leq q_{\alpha_k}[\Psi_k]
 \leq E^{\mathcal B}_{0,\alpha_k}(N,L)+1/k .
\]
The liminf is finite by upper semicontinuity, so these form energies
are bounded. By \eqref{eq:diamagnetic} and Sobolev embedding,
\[
 \sup_k\|\,|\Psi_k|\,\|_{H^1(Q_L^N)}<\infty,
 \qquad \sup_k\|\Psi_k\|_{L^p(Q_L^N)}<\infty
 \quad\text{for some }p>2.
\]
Let $T_\delta=\{X\in Q_L^N:\min_{i<j}|x_i-x_j|<\delta\}$.
Integration in one relative coordinate gives
\[
 |T_\delta|\leq\sum_{i<j}|\{X\in Q_L^N:|x_i-x_j|<\delta\}|
 \leq\binom N2 L^{2(N-1)}\pi\delta^2.
\]
Hence H\"older's inequality implies
\begin{equation}
 \sup_k\int_{T_\delta}|\Psi_k|^2\,\dd X
 \leq\sup_k\|\Psi_k\|_p^2|T_\delta|^{1-2/p}
 \leq C\delta^{2(1-2/p)}\longrightarrow0
 \qquad(\delta\downarrow0),
 \label{eq:collision-tube-mass}
\end{equation}
where $C$ depends on $N,L,p$ and the common form-energy bound,
but not on $k,\delta$.

Choose a smooth symmetric collision cutoff $0\leq\chi_\delta\leq1$,
equal to zero on $T_{\delta/2}$ and one outside $T_\delta$.
For each fixed $\delta$, the product rule and boundedness of the
magnetic coefficients on the support give
\begin{equation}
 -i\nabla_j(\chi_\delta\Psi_k)
 =\chi_\delta D_j^{\alpha_k}\Psi_k
 -\alpha_k A_j\chi_\delta\Psi_k-i(\nabla_j\chi_\delta)\Psi_k,
 \qquad
 \sup_k\|\chi_\delta\Psi_k\|_{H^1(Q_L^N)}<\infty.
 \label{eq:cutoff-h1}
\end{equation}
By \eqref{eq:cutoff-h1}, Rellich compactness and diagonal extraction
give strong $L^2$ convergence of the cutoff states for a sequence
$\delta\downarrow0$. By \eqref{eq:collision-tube-mass}, the uniform estimate
\[
 \|(1-\chi_\delta)\Psi_k\|_2^2
 \leq\int_{T_\delta}|\Psi_k|^2\,\dd X\longrightarrow0
\]
shows that the resulting subsequence of $\Psi_k$ is Cauchy in
$L^2(Q_L^N)$. By the form-energy bound, we may also extract
weakly convergent covariant derivatives. Hence
\[
 \Psi_k\to\Psi\text{ in }L^2(Q_L^N),\quad\|\Psi\|_2=1,
 \qquad
 D_j^{\alpha_k}\Psi_k\rightharpoonup D_j^\alpha\Psi
 \quad\text{in }L^2(Q_L^N;\mathbb C^2).
\]
Here the identification of the derivative limits follows by testing
against smooth compactly supported functions off $\Delta_N$, using
the strong $L^2$ convergence there and $\alpha_k\to\alpha$.
The limit $\Psi$ is symmetric and belongs to
$\mathcal Q^{\mathcal N}_{0,\alpha}(N,L)$ by
\eqref{eq:neumann-domain}.

In the Dirichlet case, for each fixed $\delta$,
$\chi_\delta\Psi_k\in H^1_0(Q_L^N)$ by \cref{lem:domains}.
The cutoff states converge strongly in $L^2$ to
$\chi_\delta\Psi$ and are bounded in $H^1$ by \eqref{eq:cutoff-h1}, so
$\chi_\delta\Psi\in H^1_0(Q_L^N)$ by weak closedness.
Since $\chi_\delta=1$ away from the collision tube, this gives zero
local outer trace off $\Delta_N$. The characterization in
\cref{lem:domains} shows that
$\Psi\in\mathcal Q^{\mathcal D}_{0,\alpha}(N,L)$.

Finally, weak lower semicontinuity of the squared $L^2$ norm of the
covariant derivatives yields
\[
 \begin{aligned}
 E^{\mathcal B}_{0,\alpha}(N,L)
 &\leq q_\alpha[\Psi]=\sum_{j=1}^N\|D_j^\alpha\Psi\|_2^2\\
 &\leq\liminf_{k\to\infty}\sum_{j=1}^N\|D_j^{\alpha_k}\Psi_k\|_2^2\\
 &=\liminf_{k\to\infty}E^{\mathcal B}_{0,\alpha_k}(N,L).
 \end{aligned}
\]
Together with upper semicontinuity, this proves continuity.
\end{proof}

\section{Boundary comparison and density correction}
\label{sec:boundary}

For the thermodynamic proof we first compare the outer boundary
conditions by deforming the whole configuration, then decouple
disjoint boxes by an exact gauge transformation, and finally
control the energy cost of assembling boxes at the prescribed density.

\subsection{Magnetic boundary deformation}

\begin{proposition}[Magnetic boundary deformation]\label{prop:boundary}
For $a\geq0$, $N\geq1$, $L>0$, $\alpha\in[0,1]$ and
 $0<h\leq L/4$, there is an $L^2$-isometry $\mathcal T_h$ from
 $\mathcal Q^{\mathcal N}_{a,\alpha}(N,L)$ into
 $\mathcal Q^{\mathcal D}_{a,\alpha}(N,L+2h)$ satisfying
\begin{equation}
 q_\alpha[\mathcal T_h\Psi]
 \leq q_\alpha[\Psi]+CNh^{-2}\|\Psi\|_2^2.
 \label{eq:boundary-form}
\end{equation}
Here the quadratic forms on the left- and right-hand sides
are evaluated on $Q_{L+2h}^N$ and $Q_L^N$, respectively,
and $C$ is a universal constant. In particular,
\begin{equation}
 E^{\mathcal D}_{a,\alpha}(N,L+2h)
 \leq E^{\mathcal N}_{a,\alpha}(N,L)+CNh^{-2}.
 \label{eq:boundary}
\end{equation}
\end{proposition}

\begin{proof}
The idea is to pull back the Neumann state to a slightly larger square.
 The coordinate map must be contracting to preserve the hard core under
 the pullback. Its Jacobian must vanish at the outer boundary to impose
 Dirichlet conditions without losing norm. Finally, the statistical
 vector potential must transform covariantly; this is achieved by the
 globally single-valued phase in Step 2.

\emph{Step 1: a contracting coordinate map.}
 Choose a smooth $u:[0,\infty)\to[0,1]$, positive on $(0,\infty)$,
 with $u(t)=t$ near zero and $u(t)=1$ for $t\geq1$. On $[0,L+2h]$
 define
\[
 \begin{gathered}
 w_h(t)=u(t/h)u((L+2h-t)/h),\\
 s_h=\frac{L}{\int_0^{L+2h}w_h(t)^2\,\dd t},\qquad
 f_h(t)=s_h\int_0^t w_h(r)^2\,\dd r.
 \end{gathered}
\]
Since $w_h=1$ on $[h,L+h]$ and is positive in the boundary layers,
\[
 \int_0^{L+2h}w_h^2\,\dd t
 = L+2h\int_0^1 u(r)^2\,\dd r>L,
 \qquad 0<s_h<1.
\]
In particular,
\begin{equation}
\label{eq:boundsonf}
    f_h(0)=0,\quad f_h(L+2h)=L,\qquad
 0<f_h'(t)=s_hw_h(t)^2\leq s_h\quad(0<t<L+2h).
\end{equation}
Define the one-particle coordinate map
\[
 \phi_h(\xi_1,\xi_2)
 =\bigl(f_h(\xi_1),f_h(\xi_2)\bigr),
 \qquad (\xi_1,\xi_2)\in Q_{L+2h}.
\]
Then, by \eqref{eq:boundsonf}, $\phi_h$ maps $Q_{L+2h}$ diffeomorphically onto $Q_L$, induces
the configuration map
\[
 Y=\Phi_h(X)
 =(\phi_h(x_1),\ldots,\phi_h(x_N))
 =(y_1,\ldots,y_N),
\] 
and satisfies
\begin{equation}
 |\phi_h(x)-\phi_h(y)|\leq s_h|x-y|.
 \label{eq:contraction}
\end{equation}
Consequently, if $Y=\Phi_h(X)\in\Omega_a(N,L)$, then
\[
 |x_i-x_j|
 \geq s_h^{-1}|y_i-y_j|
 >a/s_h\geq a,
 \qquad i\ne j.
\]
Thus $X\in\Omega_a(N,L+2h)$, so the pullback preserves
the hard-core constraint.

\emph{Step 2: exact magnetic gauge correction.}
 A change of coordinates alone would replace $A_j(X)$ by the pullback
 $D\phi_h(x_j)^T A_j(Y)$. We now show that their difference is an exact
 gradient, even though the statistical one-form itself is not globally
 exact. Identify $\mathbb R^2$ with $\mathbb C$, write $z_j$ for $x_j$,
 and let $\widehat\phi_h(z)=f_h(\Re z)+if_h(\Im z)$. For distinct
 $x,y$ represented by $z,w$,
\[
 \Re\frac{\widehat\phi_h(z)-\widehat\phi_h(w)}{z-w}
 =\frac{\sum_{\nu=1}^2(f_h(x_\nu)-f_h(y_\nu))(x_\nu-y_\nu)}{|x-y|^2}>0.
\]
The strict positivity follows from monotonicity of $f_h$.
For a complex number $\xi$ in the right half-plane, we use the
single-valued smooth argument
\[
 \arg\xi=\arctan\!\left(\frac{\Im\xi}{\Re\xi}\right)
 \in(-\pi/2,\pi/2).
\]
In particular, the strictly positive real part of each difference
quotient makes the phase
\begin{equation}
 \Theta_h(X)=\sum_{i<j}\arg
 \frac{\widehat\phi_h(z_i)-\widehat\phi_h(z_j)}{z_i-z_j}
 \label{eq:phase}
\end{equation}
smooth and single-valued off coincidences. Each summand is
unchanged by reversing the two particles, so $\Theta_h$ is symmetric.
Locally on the nonzero complex plane, every smooth branch of the
argument has gradient $\nabla\arg(x)=A(x)$. Near any noncoincident
configuration, the argument of the quotient in \eqref{eq:phase}
is the difference of the arguments of the numerator and denominator,
up to a locally constant multiple of $2\pi$. Thus differentiation
and the chain rule give
\[
 \nabla_{x_j}\Theta_h(X)
 =\sum_{k\ne j}\bigl[D\phi_h(x_j)^TA(y_j-y_k)-A(x_j-x_k)\bigr].
\]
The statistical connection therefore satisfies the exact covariance identity
\begin{equation}
 A_j(X)+\nabla_{x_j}\Theta_h(X)=D\phi_h(x_j)^TA_j(Y).
 \label{eq:gauge-transform}
\end{equation}
In particular, the phase corrects the difference of the two connections;
 it does not attempt to remove the statistical flux itself.

\emph{Step 3: isometry and Dirichlet form domain.}
 Set
\[
 \begin{aligned}
 J_h(X)&=\det D\Phi_h(X)=\prod_{j=1}^N\prod_{\nu=1}^2f_h'(x_{j,\nu}),\\
 (\mathcal T_h\Psi)(X)&=J_h(X)^{1/2}e^{i\alpha\Theta_h(X)}\Psi(Y).
 \end{aligned}
\]
Changing variables shows that
\[
 \int_{Q_{L+2h}^N}|\mathcal T_h\Psi|^2\,\dd X
 =\int_{Q_{L+2h}^N}J_h(X)|\Psi(\Phi_h(X))|^2\,\dd X
 =\int_{Q_L^N}|\Psi(Y)|^2\,\dd Y.
\]
First let $\Psi\in\mathcal C^{\mathcal N}(N,L)$, the ideal Neumann
 form core of \cref{lem:domains}. The support of $\Psi$ stays a positive distance from $\Delta_N$; by
 \eqref{eq:contraction}, so does the support of $\mathcal T_h\Psi$.
 On this support, \eqref{eq:gauge-transform} bounds the derivatives
 of the phase. The Jacobian factor
\[
 J_h^{1/2}=s_h^N\prod_{j,\nu} w_h(x_{j,\nu})
\]
is smooth up to the boundary and vanishes on every outer face, since
 $w_h(0)=w_h(L+2h)=0$. Therefore the product has bounded first
 derivatives on the collision-free support, zero outer trace and
 permutation symmetry. In particular,
\[
 \mathcal T_h\Psi\in H^1_{0,\mathrm{sym}}(Q_{L+2h}^N)
 \cap\mathcal Q^{\mathcal D}_{0,\alpha}(N,L+2h),
\]
where the magnetic form-domain assertion follows from
 \cref{lem:domains} and the separation from coincidences.

\emph{Step 4: covariant derivative and energy identity.}
 Fix a Cartesian coordinate $t=x_{j,\nu}$ and put $y=y_{j,\nu}=f_h(t)$.
 The Jacobian derivative and chain rule give
\[
 \partial_t J_h^{1/2}=\tfrac12(f_h''(t)/f_h'(t))J_h^{1/2},
 \qquad \partial_t\Psi(Y)=f_h'(t)\partial_y\Psi(Y).
\]
Using \eqref{eq:gauge-transform} in this coordinate, we compute
\begin{equation}
 \begin{aligned}
 D_{j,\nu}^\alpha(\mathcal T_h\Psi)(X)
 &=J_h^{1/2}e^{i\alpha\Theta_h}
 \left[-if_h'(t)\partial_y\Psi(Y)
   +\alpha\big(A_{j,\nu}(X)+\partial_t\Theta_h\big)\Psi(Y)
   -\frac i2\frac{f_h''(t)}{f_h'(t)}\Psi(Y)\right]\\
 &=J_h^{1/2}e^{i\alpha\Theta_h}
 \left[f_h'(t)D_{j,\nu}^\alpha\Psi(Y)
   -\frac i2\frac{f_h''(t)}{f_h'(t)}\Psi(Y)\right].
 \end{aligned}
 \label{eq:derivative}
\end{equation}
Taking the squared modulus in \eqref{eq:derivative} and changing
variables to $Y$, we use
 $\operatorname{Re}(i\overline\Psi D_{j,\nu}^\alpha\Psi)
 =\frac12\partial_y|\Psi|^2$. Thus the contribution of this coordinate is
\[
 \begin{aligned}
 \int_{Q_L^N}\left|f_h'D_{j,\nu}^\alpha\Psi
       -\frac i2\frac{f_h''}{f_h'}\Psi\right|^2\dd Y
 =\int_{Q_L^N}\bigg[&(f_h')^2|D_{j,\nu}^\alpha\Psi|^2
       +\frac14\left(\frac{f_h''}{f_h'}\right)^2|\Psi|^2\\
       &+\frac12 f_h''\partial_y|\Psi|^2\bigg]\dd Y,
 \end{aligned}
\]
where the derivatives of $f_h$ are evaluated at $t=f_h^{-1}(y)$.
 For the last term, holding all other coordinates fixed and writing
 $|\Psi|^2$ as a function of $y$, integration by parts yields
\[
 \begin{aligned}
 \int_0^L f_h''(f_h^{-1}(y))\,\partial_y|\Psi|^2\,\dd y
 &=\int_0^{L+2h} f_h''(t)\,\partial_t|\Psi(f_h(t))|^2\,\dd t\\
 &=-\int_0^{L+2h} f_h^{\prime\prime\prime}(t)|\Psi(f_h(t))|^2\,\dd t\\
 &=-\int_0^L \frac{f_h^{\prime\prime\prime}(t)}{f_h'(t)}|\Psi|^2\,\dd y.
 \end{aligned}
\]
There is no boundary term because $f_h''=2s_hw_hw_h'$ vanishes at both
 endpoints. The integrals are finite: $f_h'$ vanishes quadratically
 there, and
\[
 \int_0^L\left(\frac{f_h''(t)}{f_h'(t)}\right)^2\dd y
 =\int_0^{L+2h}\frac{(f_h''(t))^2}{f_h'(t)}\,\dd t<\infty,\qquad
 \int_0^L\frac{|f_h^{\prime\prime\prime}(t)|}{f_h'(t)}\,\dd y
 =\int_0^{L+2h}|f_h^{\prime\prime\prime}(t)|\,\dd t<\infty.
\]
Summing over the coordinates proves the energy identity
\begin{equation}
 \begin{aligned}
 q_\alpha[\mathcal T_h\Psi]
 =\sum_{j=1}^N\sum_{\nu=1}^2\int_{Q_L^N}
 \Big[(f_h'(t))^2|D_{j,\nu}^\alpha\Psi|^2
       +W_h(t)|\Psi|^2\Big]\dd Y,
 \qquad t=f_h^{-1}(y_{j,\nu}),
 \end{aligned}
 \label{eq:energy-identity}
\end{equation}
with
\[
 \begin{aligned}
 W_h&=\frac14\left(\frac{f_h''}{f_h'}\right)^2
         -\frac12\frac{f_h^{\prime\prime\prime}}{f_h'}\\
 &=\left(\frac{w_h'}{w_h}\right)^2
       -\frac{(w_h')^2+w_hw_h''}{w_h^2}
 =-\frac{w_h''}{w_h}.
 \end{aligned}
\]
This cancellation is the reason for choosing $f_h'=s_hw_h^2$ with
 $w_h$ linear near the endpoints. The quotient vanishes there and in the
 bulk. On the remaining transition layers, $w_h$ is bounded below by a
 fixed positive constant and $|w_h''|\leq Ch^{-2}$, so
 $\|W_h\|_\infty\leq Ch^{-2}$. Since $f_h'\leq s_h<1$,
 \eqref{eq:energy-identity} gives
\[
 q_\alpha[\mathcal T_h\Psi]\leq s_h^2 q_\alpha[\Psi]
           +CNh^{-2}\|\Psi\|_2^2
 \leq q_\alpha[\Psi]+CNh^{-2}\|\Psi\|_2^2.
\]

\emph{Step 5: extension to both form domains.}
 For $a=0$, approximate $\Psi\in\mathcal Q^{\mathcal N}_{0,\alpha}(N,L)$
 in form norm by $\Psi_k\in\mathcal C^{\mathcal N}(N,L)$.
 The isometry and \eqref{eq:boundary-form}, already proved on the
 core and applied to $\Psi_k-\Psi_l$, show that the transformed sequence
 is Cauchy in the ideal Dirichlet form norm.
 Its $L^2$ limit is $\mathcal T_h\Psi$, so closedness yields Dirichlet
 membership and extends the estimate to the whole ideal Neumann
 form domain.
 For $a>0$, the common domain \eqref{eq:common-domain} embeds the
 hard-core Neumann state into the ideal domain. The contraction gives
\[
 (\mathcal T_h\Psi)(X)\ne0
 \ \Longrightarrow\ |y_i-y_j|>a
 \ \Longrightarrow\ |x_i-x_j|>a/s_h>a
 \qquad(i\ne j),
\]
up to null sets. Hence $\mathcal T_h\Psi\in
 \mathcal Q^{\mathcal D}_{a,\alpha}(N,L+2h)$, again by
 \eqref{eq:common-domain}. The norm and energy are unchanged by zero
 extension, proving \eqref{eq:boundary-form} for all $a\geq0$.
 Taking the infimum over normalized states proves \eqref{eq:boundary}.
\end{proof}

\begin{remark}[Why ordinary localization is insufficient]
Since
\[
 E^{\mathcal N}_{a,\alpha}(N,L)
 \leq E^{\mathcal D}_{a,\alpha}(N,L),
\]
the natural question in establishing boundary independence is
whether
\[
 E^{\mathcal D}_{a,\alpha}(N,L)
 -
 E^{\mathcal N}_{a,\alpha}(N,L)
 =o(L^2)
\]
as $L\to\infty$ and $N/L^2\to\rho$ at fixed admissible
parameters.

For quantum gases with nonnegative scalar pair interactions,
the usual boundary-localization argument separates the interior
and boundary particles. The interactions involving the discarded
particles are nonnegative and may therefore be omitted in a
lower bound. After controlling the localization error and the
loss of particles, one obtains a comparison with an isolated
interior Dirichlet problem.

For anyons, although the magnetic IMS formula remains valid,
the covariant derivatives of the retained particles still contain
the vector potentials generated by the discarded particles.
Indeed, for a partition of the particle labels into interior
and boundary sets $I$ and $J$, respectively, we have
\[
 D_j^\alpha
 =
 -i\nabla_{x_j}
 +\alpha\sum_{\substack{k\in I\\k\ne j}}A(x_j-x_k)
 +\alpha\sum_{k\in J}A(x_j-x_k),
 \qquad j\in I.
\]
The last sum cannot simply be discarded in a lower bound,
since $|u+v|^2\geq|u|^2$ does not hold in general.

Exact gauge removal of cross-region vector potentials is
available between disjoint boxes
\cite[Lemmas~3.1 and~4.2]{LundholmSeiringer2018}.
However, sharp restriction to such boxes gives local Neumann
form domains and does not impose a Dirichlet trace.
Smooth localization, on the other hand, generally requires
overlapping supports.

Already for ideal anyons, a particle assigned to the boundary
region may have a position $y$ in the interior localization
region. An interior particle can then traverse a positively
oriented loop $\gamma$ winding once around $y$ and enclosing
no other particle. Since
\[
 \oint_\gamma A(x-y)\cdot\dd x=2\pi,
 \qquad
 \exp\left(
 i\alpha\oint_\gamma A(x-y)\cdot\dd x
 \right)=e^{2\pi i\alpha},
\]
the corresponding statistical potential cannot be removed
by a single-valued gauge on the entire interior region when
$0<\alpha<1$. Introducing a branch cut does not resolve this
problem, since the resulting phase discontinuity generally
violates the isolated magnetic form-domain condition.

Moreover, a subextensive boundary occupation alone does not
justify restricting the localized state to assignment sectors
that avoid this difficulty. For example, suppose that
$K_L\asymp L$ particles lie in the overlap region, each with
boundary-assignment weight at least $p>0$. Under product
localization, the total assignment weight of the sectors
in which none of these particles is assigned to the boundary
is at most
\[
 (1-p)^{K_L}\longrightarrow0,
\]
even though $K_L=o(N)$ at fixed density.
Thus an estimate on the number of boundary particles alone
does not ensure that such a restriction loses negligible norm.

Alternatively, keeping all particles and imposing the
Dirichlet condition through a product cutoff avoids the
conditional gauge-removal problem. However, the energy of
the normalized cutoff state then depends on both the cutoff
error and the retained norm, neither of which is sufficiently
controlled by a boundary occupation estimate alone.

For a positive hard-core radius, suitable localization
geometries may exclude the offending winding paths.
Such an argument, however, requires additional geometric
control and does not automatically extend to ideal anyons.
Consequently, the standard boundary-localization argument
for scalar interactions does not directly establish boundary
independence for the anyon model.

Proposition~\ref{prop:boundary} avoids these difficulties by
deforming the entire configuration rather than discarding
particles. The key observation is that, although the
statistical connection is not globally exact, the difference
between the original connection and its pullback under the
coordinate deformation is an exact gradient, as expressed
in \eqref{eq:gauge-transform}. The corresponding
single-valued phase therefore transports the statistical
connection without changing its flux, while the Jacobian
factor imposes the Dirichlet trace and preserves the norm.

The comparison \eqref{eq:boundary} holds uniformly for both
ideal and hard-core anyons. In particular, choosing $h\to\infty$ with $h/L\to0$ yields
a subextensive energy error and an asymptotically negligible
change in density. Together with the box-filling and
density-correction arguments below, this establishes the
common thermodynamic limit in \cref{sec:proof-main}.

For $a>0$, we retain the enlarged-box comparison because
rescaling the enlarged square back to $Q_L$ would also
change the hard-core radius.
\end{remark}

\subsection{Neumann bracketing and Dirichlet box filling}

In the following lemma, $n_p$ denotes the nonnegative integer
number of particles assigned to the $p$-th box.
An occupation $n\geq1$ in a box of side length $b$ is called
feasible if $\Omega_a(n,b)\ne\varnothing$.
We also regard the empty occupation as feasible and adopt
the convention
\[
 E^{\mathcal B}_{a,\alpha}(0,b)=0.
\]

\begin{lemma}[Neumann bracketing and Dirichlet box filling]
\label{lem:boxes}
Let $B_1,\ldots,B_M\subset Q_L$ be disjoint open squares
with sides parallel to the coordinate axes and side lengths
$b_1,\ldots,b_M$, respectively.

\smallskip\noindent
\textup{(i)} \textbf{Neumann lower bound.}
If the boxes tile $Q_L$ up to null sets, then
\begin{equation}
 E^{\mathcal N}_{a,\alpha}(N,L)
 \geq
 \min_{\sum_{p=1}^M n_p=N}
 \sum_{p=1}^M E^{\mathcal N}_{a,\alpha}(n_p,b_p).
 \label{eq:bracket}
\end{equation}

\smallskip\noindent
\textup{(ii)} \textbf{Dirichlet upper bound.}
If $\operatorname{dist}(B_p,B_q)\geq a$ for $p\ne q$,
then for every occupation vector with
$\sum_{p=1}^M n_p=N$,
\begin{equation}
 E^{\mathcal D}_{a,\alpha}(N,L)
 \leq
 \sum_{p=1}^M E^{\mathcal D}_{a,\alpha}(n_p,b_p).
 \label{eq:fill}
\end{equation}
\end{lemma}

\begin{proof}
\emph{Cross-box gauge.}
The goal is to remove the vector potentials between particles in
different boxes, leaving only the statistical interactions within
each box. For $p\ne q$, the convex set $B_p-B_q$ avoids zero, so
the curl-free vector field $A$ has a real primitive there.
Choose the corresponding pair phase $\vartheta_{pq}(x,y)$ for
$p<q$, and define the reverse phase by
$\vartheta_{qp}(y,x)=\vartheta_{pq}(x,y)$. Then
\[
 \nabla_x\vartheta_{pq}(x,y)=A(x-y),\qquad
 \nabla_y\vartheta_{pq}(x,y)=A(y-x).
\]

To specify which particles occupy each box, use an assignment
$I=(I_1,\ldots,I_M)$: the sets $I_p$ form an ordered partition of
the labels $\{1,\ldots,N\}$ into possibly empty subsets, with $I_p$
containing precisely the labels assigned to $B_p$.
The corresponding box occupation is $n_p=|I_p|$.
For each particle $j$, let $p(j)$ be the unique box index such
that $j\in I_{p(j)}$. The associated configuration sector is
\[
 U_I=\{X\in Q_L^N:x_j\in B_{p(j)}\text{ for every }j\}
     =\prod_{j=1}^N B_{p(j)}.
\]
Thus, on $U_I$, each particle is restricted to its assigned box.
Define the cross-box phase and the vector potential within that box by
\[
 \Theta_I(X)=\sum_{\substack{i<j\\p(i)\ne p(j)}}
 \vartheta_{p(i)p(j)}(x_i,x_j),\qquad
 A_j^{\mathrm{int}}(X)=\sum_{\substack{k\ne j\\p(k)=p(j)}}A(x_j-x_k).
\]
The reversal convention for $\vartheta_{pq}$ makes the pair
summands independent of the order of the two particle labels.
In particular, $\Theta_I$ is symmetric under permutations of
the particles within each $I_p$. It is also invariant under
simultaneous relabeling of the particles and their assignments:
if $(\sigma X)_j=x_{\sigma^{-1}(j)}$ and
$\sigma I=(\sigma(I_1),\ldots,\sigma(I_M))$, then
\begin{equation}
 \Theta_{\sigma I}(\sigma X)=\Theta_I(X).
 \label{eq:cross-box-relabeling}
\end{equation}
Differentiating the cross-box phase gives
\[
 \nabla_j\Theta_I(X)
 =\sum_{k:\,p(k)\ne p(j)}A(x_j-x_k)
 =A_j(X)-A_j^{\mathrm{int}}(X).
\]
It follows from the product rule that
\begin{equation}
 \begin{aligned}
 (-i\nabla_j+\alpha A_j^{\mathrm{int}})(e^{i\alpha\Theta_I}\Psi)
 &=e^{i\alpha\Theta_I}(-i\nabla_j+\alpha\nabla_j\Theta_I
                              +\alpha A_j^{\mathrm{int}})\Psi\\
 &=e^{i\alpha\Theta_I}D_j^\alpha\Psi .
 \end{aligned}
 \label{eq:cross-box-gauge}
\end{equation}
This identity removes the cross-box vector potentials on the
sector $U_I$ and requires no regularity across the artificial
interfaces between boxes.

\emph{(i) Neumann lower bound.}
Let $\Psi\in\mathcal Q^{\mathcal N}_{a,\alpha}(N,L)$ be normalized.
On each assignment sector set
$\widetilde\Psi_I=e^{i\alpha\Theta_I}\Psi|_{U_I}$.
To estimate the energy of the particles in a given box $B_p$,
write $X_{I_p}$ for their coordinates and $Y$ for the coordinates
of all particles outside $I_p$, which are held fixed.
By \eqref{eq:cross-box-gauge} and Fubini's theorem,
\[
 \begin{aligned}
 &\int\dd Y\sum_{j\in I_p}\int_{B_p^{n_p}}
 |(-i\nabla_j+\alpha A_j^{\mathrm{int}})
          \widetilde\Psi_I(X_{I_p},Y)|^2\,\dd X_{I_p}\\
 &\hspace{25mm}=\sum_{j\in I_p}\int_{U_I}|D_j^\alpha\Psi|^2\,\dd X
 <\infty .
 \end{aligned}
\]
Thus, for almost every fixed $Y$, the slice
$\widetilde\Psi_I(\cdot,Y)$ has square-integrable internal covariant
derivatives and is symmetric in the variables $X_{I_p}$ by the
symmetry of $\Theta_I$. It also satisfies the internal hard-core
constraint by \eqref{eq:common-domain}. By
\eqref{eq:neumann-domain} and \eqref{eq:common-domain}, the slice
belongs to the local Neumann form domain on $B_p$ (identified
with $Q_{b_p}$ by translation). Applying the local variational
principle to this possibly unnormalized slice and integrating
in $Y$ gives
\begin{equation}
 \begin{aligned}
 \sum_{j\in I_p}\int_{U_I}|D_j^\alpha\Psi|^2\,\dd X
 &\geq E^{\mathcal N}_{a,\alpha}(n_p,b_p)
 \int\dd Y\int_{B_p^{n_p}}|\widetilde\Psi_I(X_{I_p},Y)|^2
       \,\dd X_{I_p}\\
 &=E^{\mathcal N}_{a,\alpha}(n_p,b_p)\|\Psi\|_{L^2(U_I)}^2.
 \end{aligned}
 \label{eq:sector-neumann-bound}
\end{equation}
Empty groups are omitted, and sectors of zero norm contribute zero.
If a sector has positive norm, its occupations are feasible by the
support condition. Since the assignment sectors partition $Q_L^N$
up to null sets, $\sum_I\|\Psi\|_{L^2(U_I)}^2=1$.
Summing \eqref{eq:sector-neumann-bound} over the boxes and the
positive-norm sectors yields
\[
 \begin{aligned}
 q_\alpha[\Psi]
 &\geq\sum_{I:\,\|\Psi\|_{L^2(U_I)}>0}
      \|\Psi\|_{L^2(U_I)}^2\sum_p E^{\mathcal N}_{a,\alpha}(n_p,b_p)\\
 &\geq\min_{\sum_p n_p=N}\sum_p E^{\mathcal N}_{a,\alpha}(n_p,b_p).
 \end{aligned}
\]
Taking the infimum proves \eqref{eq:bracket}.
The derivatives of the cross-box phase need not be bounded at
the artificial interfaces: \eqref{eq:cross-box-gauge} gives the required
internal magnetic derivatives, and the Neumann form domain
imposes no interface trace condition.

\emph{(ii) Dirichlet upper bound.}
Fix a feasible occupation vector $(n_p)$ and, for each occupied
box, choose a normalized symmetric smooth compactly supported
Dirichlet trial $\varphi_p$ on that box with its collision
exclusions. Such trials approximate the local Dirichlet form
infima by \cref{lem:domains} and the definition of the ideal
Dirichlet domain. For each assignment $I$ realizing $(n_p)$,
define
\[
 F_I(X)=e^{-i\alpha\Theta_I(X)}\prod_{p=1}^M\varphi_p(X_{I_p})
 \quad (X\in U_I),
\]
and extend by zero outside $U_I$. The factor for an empty box is one.
The separated boxes and compact supports ensure the global hard-core
constraint (and avoidance of coincidences for $a=0$).
Indeed, distinct boxes have distance at least $a$, and particles
in the compact supports lie strictly inside their assigned boxes.

The inverse gauge transformation in \eqref{eq:cross-box-gauge}
gives, for $j\in I_p$,
\[
 D_j^\alpha F_I=e^{-i\alpha\Theta_I}
 (D_j^{\alpha,\mathrm{int}}\varphi_p)\prod_{q\ne p}\varphi_q,
 \qquad D_j^{\alpha,\mathrm{int}}=-i\nabla_j+\alpha A_j^{\mathrm{int}}.
\]
Thus the normalization and the energy factorize:
\begin{equation}
 \begin{aligned}
 \|F_I\|_2^2&=\prod_p\|\varphi_p\|_2^2=1,\\
 q_\alpha[F_I]&=\sum_p q_\alpha[\varphi_p].
 \end{aligned}
 \label{eq:sector-factorization}
\end{equation}
To obtain a symmetric $N$-particle wave function, let
$K=N!/\prod_p n_p!$ be the number of assignments realizing the
given occupations, and put
\[
 \Psi=K^{-1/2}\sum_I F_I .
\]
The symmetry of the local trials and \eqref{eq:cross-box-relabeling}
imply
$F_{\sigma I}(\sigma X)=F_I(X)$; hence $\Psi$ is symmetric under
all particle permutations. Distinct assignment sectors are disjoint,
and the trials are compactly supported inside them. Consequently
the cross terms in the norm and energy vanish, and
\eqref{eq:sector-factorization} gives
\[
 \|\Psi\|_2^2=K^{-1}\sum_I\|F_I\|_2^2=1,\qquad
 q_\alpha[\Psi]=K^{-1}\sum_I q_\alpha[F_I]
              =\sum_p q_\alpha[\varphi_p].
\]
The constructed state satisfies the global Dirichlet condition.
Taking local infima proves \eqref{eq:fill}; this is the separated-box
construction of \cite[Lemma~3.1]{LundholmSeiringer2018}.
\end{proof}

\subsection{Density correction}

\begin{remark*}[A uniform trial-state bound]
We construct trial states whose energy is at most linear in the
particle number at a density strictly larger than the prescribed
density $\rho$. The additional particle capacity will be used in
the density-correction argument below.

Fix $a,\rho$ as in \cref{thm:main}. Since
$\rho a^2<2/\sqrt3$, we may choose a lattice spacing $s$ such that
\[
 a<s<\sqrt{\frac{2}{\sqrt3\rho}}.
\]
Consider a triangular lattice with nearest-neighbour distance $s$.
Its fundamental cell has area $\sqrt3s^2/2$, and hence its density is
\[
 \rho_*=\frac{2}{\sqrt3s^2}>\rho.
\]
The triangular lattice allows us to cover the full admissible
density range below close packing.

Choose $d>0$ such that $\sqrt2d<s-a$, and place a square of side
$d$ centred at each lattice point. If $z_p$ and $z_q$ are distinct
lattice points and $x$ and $y$ belong to their respective squares,
then
\[
 \begin{aligned}
 |x-y|
 &\geq |z_p-z_q|-|x-z_p|-|y-z_q|\\
 &\geq s-\sqrt2d>a.
 \end{aligned}
\]
Thus placing at most one particle in each microscopic square
automatically preserves the hard-core constraint.

Let $P_b$ be the number of lattice centres whose closed squares
of side $d$ are contained in $Q_b$. Since the lattice has density
$\rho_*$ and the boundary correction involves only a strip of
fixed width along $\partial Q_b$, we have
\begin{equation}
 P_b=\rho_*b^2+O(b).
 \label{eq:lattice-count}
\end{equation}

For any $n\leq P_b$, place one particle in each of $n$ such
squares. The statistical interaction between distinct squares
is removed by the gauge transformation in the Dirichlet upper
bound of \cref{lem:boxes}. Since each occupied square
contains only one particle, the remaining local energy is the
ordinary one-particle Dirichlet energy. In particular,
\[
 E^{\mathcal D}_{a,\alpha}(1,d)
 =\frac{2\pi^2}{d^2},
\]
independently of $a$ and $\alpha$.
Consequently, by \eqref{eq:fill},
\begin{equation}
 \begin{aligned}
 E^{\mathcal N}_{a,\alpha}(n,b)
 &\leq E^{\mathcal D}_{a,\alpha}(n,b)\\
 &\leq n E^{\mathcal D}_{a,\alpha}(1,d)
 =C_*n,
 \qquad 0\leq n\leq P_b,
 \end{aligned}
 \label{eq:linear-upper}
\end{equation}
where $C_*=2\pi^2/d^2$ depends only on the chosen $a$ and $\rho$,
and is independent of $n$, $b$ and $\alpha$.

In particular, along any canonical sequence
$L\to\infty$ and $N/L^2\to\rho$, we have
\[
 \frac{N}{L^2}\longrightarrow\rho
 <\rho_*=\lim_{L\to\infty}\frac{P_L}{L^2}.
\]
Thus $N\leq P_L$ for sufficiently large $L$, and both boundary
energies are bounded by $C_*N$, uniformly in $\alpha$.

Moreover, \eqref{eq:lattice-count} gives
\begin{equation}
 P_b-\rho(b+2a)^2
 =(\rho_*-\rho)b^2+O(b)
 \geq\varepsilon b^2
 \label{eq:lattice-margin}
\end{equation}
for some $\varepsilon>0$ and all sufficiently large $b$.
Together with \eqref{eq:linear-upper}, this provides the
additional particle capacity at controlled energy cost needed
in \cref{lem:correction}.

\end{remark*}

\begin{definition*}
For admissible $a,\alpha,\rho$, define the Dirichlet upper
thermodynamic energy by
\[
 \overline e_{a,\alpha}(\rho)
 :=
 \limsup_{\substack{L\to\infty\\N/L^2\to\rho}}
 \frac{E^{\mathcal D}_{a,\alpha}(N,L)}{L^2},
\]
where the limsup is taken over all thermodynamic sequences
with limiting density $\rho$.
\end{definition*}

\begin{lemma}[Density correction]\label{lem:correction}
Fix $a,\rho$ as in \cref{thm:main}. Let $b$ be sufficiently large,
$T=b+2a$, and $q=\rho T^2$. For any finite list of feasible
occupations $n_1,\ldots,n_J$ in $Q_b$, $J\geq1$, with mean
$\mu=J^{-1}\sum_{j=1}^J n_j$, we have
\begin{equation}
 \overline e_{a,\alpha}(\rho)
 \leq\frac1{T^2}\left[
 \frac1J\sum_{j=1}^J E^{\mathcal D}_{a,\alpha}(n_j,b)
 +C_{a,\rho}(q-\mu)_+\right],
 \label{eq:correction}
\end{equation}
where $C_{a,\rho}$ is independent of $b,J,\alpha$ and the occupation
list. For a fixed $b$ and list, the right-hand side also bounds
the limsup of $E^{\mathcal D}_{a,\alpha_k}(N_k,L_k)/L_k^2$ whenever
$L_k\to\infty$, $N_k/L_k^2\to\rho$, and $\alpha_k\to\alpha$.
\end{lemma}

\begin{proof}
We will use the given list of local Dirichlet states to construct
a global trial state with exactly $N$ particles at the prescribed
density. If the list has too high a mean occupation, we replace
a suitable fraction of the boxes by empty ones. If the mean is
too low, we use the more densely occupied boxes constructed in
the preceding remark. The strict density margin in that
construction ensures a cost proportional to the occupation deficit.

\emph{Step 1: the required mean occupation.}
Fix $b$ and the list, and consider an arbitrary canonical sequence
$L\to\infty$, $N/L^2\to\rho$. Place $M=\lfloor L/T\rfloor^2$ squares of side $b$ in $Q_L$
on a square grid with spacing $T=b+2a$.
The distance between distinct squares is at least $2a$,
so the separation condition in \eqref{eq:fill} is satisfied. The mean occupation necessary to accommodate
exactly $N$ particles is $q_L=N/M$, and
\begin{equation}
 \begin{gathered}
 \frac{M}{L^2}=\frac{\lfloor L/T\rfloor^2}{L^2}\longrightarrow T^{-2},\\
 q_L=\frac{N/L^2}{M/L^2}\longrightarrow\rho T^2=q .
 \end{gathered}
 \label{eq:required-occupation}
\end{equation}
By \eqref{eq:lattice-margin}, for sufficiently large $b$ we have
$P_b-q\geq\varepsilon b^2$, with $\varepsilon>0$ depending only
on the chosen parameters $a,\rho$. In particular,
\eqref{eq:required-occupation} implies, for all large $L$ at fixed $b$,
\begin{equation}
 P_b-q_L\geq\tfrac12\varepsilon b^2>0.
 \label{eq:capacity-margin}
\end{equation}
We may therefore use the known feasible occupation $P_b>q_L$,
whose energy is bounded by $C_*P_b$ according to
\eqref{eq:linear-upper}.

\emph{Step 2: proportions in the given occupation list.}
For each nonnegative integer $n$, define the fraction of boxes
in the list with occupation $n$ by
\[
 p_n=\frac{\#\{j:n_j=n\}}{J}.
\]
The mean occupation $\mu$ and mean energy $\mathcal E$ of the
list are then given by the following identities, where occupations
of zero weight are omitted from the energy sums:
\begin{equation}
 \sum_n p_n=1,\qquad
 \sum_n np_n=\mu,\qquad
 \mathcal E=\sum_n p_n E^{\mathcal D}_{a,\alpha}(n,b)
           =\frac1J\sum_{j=1}^J E^{\mathcal D}_{a,\alpha}(n_j,b).
 \label{eq:initial-proportions}
\end{equation}
Our task is to modify these box proportions so that their mean
occupation equals $q_L$, at a controlled energy cost.

\emph{Step 3: correcting the mean.}
If $q_L<\mu$, replace the fraction $1-q_L/\mu$ of the original
list proportions by empty boxes. More precisely, define
\[
 \widetilde p_n=\frac{q_L}{\mu}p_n+
          \left(1-\frac{q_L}{\mu}\right)\mathbf 1_{\{n=0\}} .
\]
By \eqref{eq:initial-proportions}, these weights are nonnegative,
sum to one, and their mean is
\[
 \sum_n n\widetilde p_n
 =\frac{q_L}{\mu}\sum_n np_n
  +\left(1-\frac{q_L}{\mu}\right)0
 =q_L.
\]
Since an empty box has zero energy and the other local energies
are nonnegative,
\[
 \begin{aligned}
 \sum_n\widetilde p_nE^{\mathcal D}_{a,\alpha}(n,b)
 &=\frac{q_L}{\mu}\sum_n p_nE^{\mathcal D}_{a,\alpha}(n,b)\\
 &=\frac{q_L}{\mu}\mathcal E\leq\mathcal E .
 \end{aligned}
\]
Thus reducing the mean occupation requires no additional energy.

If $q_L>\mu$, choose a fraction $\theta$ of boxes to have occupation
$P_b$ and retain the original proportions in the remaining fraction
$1-\theta$. To achieve the required mean, solve
$(1-\theta)\mu+\theta P_b=q_L$, which gives
\[
 \theta=\frac{q_L-\mu}{P_b-\mu}\in(0,1),\qquad
 \widetilde p_n=(1-\theta)p_n+\theta\mathbf 1_{\{n=P_b\}} .
\]
Again, by \eqref{eq:initial-proportions}, $\sum_n\widetilde p_n=1$, and
\[
 \sum_n n\widetilde p_n=(1-\theta)\mu+\theta P_b=q_L .
\]
Using \eqref{eq:initial-proportions}, the bound \eqref{eq:linear-upper}
for the higher occupation $P_b$ and nonnegativity of $\mathcal E$,
we obtain
\[
 \begin{aligned}
 \sum_n\widetilde p_n E^{\mathcal D}_{a,\alpha}(n,b)
 &=(1-\theta)\mathcal E+
               \theta E^{\mathcal D}_{a,\alpha}(P_b,b)\\
 &\leq\mathcal E+\theta C_*P_b\\
 &=\mathcal E+\frac{C_*P_b}{P_b-\mu}(q_L-\mu)\\
 &\leq\mathcal E+\frac{C_*P_b}{P_b-q_L}(q_L-\mu)\\
 &\leq\mathcal E+C_{a,\rho}(q_L-\mu).
 \end{aligned}
\]
The last constant is independent of $b$ and the list by
\eqref{eq:lattice-count} and \eqref{eq:capacity-margin}, which give
$P_b=O(b^2)$ and $P_b-q_L\geq\tfrac12\varepsilon b^2$ for large $L$.
It is independent of $\alpha$ by \eqref{eq:linear-upper}.

If $q_L=\mu$, keep $\widetilde p_n=p_n$. Thus in all cases we
have obtained nonnegative proportions satisfying
\begin{equation}
 \begin{gathered}
 \sum_n\widetilde p_n=1,\qquad
 \sum_n n\widetilde p_n=q_L,\\
 \sum_n\widetilde p_n E^{\mathcal D}_{a,\alpha}(n,b)
 \leq\mathcal E+C_{a,\rho}(q_L-\mu)_+.
 \end{gathered}
 \label{eq:corrected-proportions}
\end{equation}

\emph{Step 4: realizing integer occupations.}
The numbers $M\widetilde p_n$ give the desired numbers of boxes
of each occupation, but need not be integers. Let
$S=\{0,n_1,\ldots,n_J,P_b\}$, a fixed finite set containing the
support of $\widetilde p$. First assign
$\lfloor M\widetilde p_n\rfloor$ boxes to occupation $n$.
By the normalization in \eqref{eq:corrected-proportions}, the
number of unassigned boxes is
\begin{equation}
 \begin{aligned}
 M_0&=M-\sum_n\lfloor M\widetilde p_n\rfloor\\
    &=\sum_n(M\widetilde p_n-\lfloor M\widetilde p_n\rfloor)
    \leq |S|.
 \end{aligned}
 \label{eq:unassigned-boxes}
\end{equation}
The particles not yet assigned to a box number
\[
 \begin{aligned}
 R_0&=N-\sum_n n\lfloor M\widetilde p_n\rfloor\\
    &=\sum_n n(M\widetilde p_n-\lfloor M\widetilde p_n\rfloor),
 \end{aligned}
\]
where the second equality uses the mean-occupation identity in
\eqref{eq:corrected-proportions}, namely
$N=Mq_L=M\sum_n n\widetilde p_n$. Since the rounding differences
are nonnegative, \eqref{eq:unassigned-boxes} gives
\begin{equation}
 0\leq R_0\leq
 (\max S)\sum_n(M\widetilde p_n-\lfloor M\widetilde p_n\rfloor)
 =M_0\max S .
 \label{eq:rounding-bound}
\end{equation}
Every occupation up to $\max S$ is feasible: starting from a
configuration of $\max S$ particles, one can delete particles
while preserving all hard-core distances. By \eqref{eq:rounding-bound},
the remaining $R_0$ particles can be placed in the $M_0$ unassigned
boxes with at most $\max S$ particles in each. Since
$M_0\leq |S|$ by \eqref{eq:unassigned-boxes}, their total energy
cost is at most
\begin{equation}
 |S|\max_{0\leq n\leq\max S}E^{\mathcal D}_{a,\alpha}(n,b)
 \leq C_{a,b,S},
 \label{eq:rounding-energy}
\end{equation}
where the constant is independent of $L,N$ and $\alpha$ by
\cref{lem:finite-continuity} and the periodicity in
\eqref{eq:scaling-symmetry}. Here $a$ is fixed, as are $b$ and $S$;
no uniformity in $b$ or $S$ is needed for this rounding cost.

\emph{Step 5: global trial state and the thermodynamic limit.}
We now have exactly $N$ particles distributed in the $M$ separated
boxes. Applying \eqref{eq:fill} and the rounding energy bound
\eqref{eq:rounding-energy}, and using the nonnegativity of the local
energies together with $\lfloor M\widetilde p_n\rfloor\leq
M\widetilde p_n$ and the energy estimate in
\eqref{eq:corrected-proportions}, we obtain
\[
 \begin{aligned}
 E^{\mathcal D}_{a,\alpha}(N,L)
 &\leq\sum_n\lfloor M\widetilde p_n\rfloor
          E^{\mathcal D}_{a,\alpha}(n,b)+C_{a,b,S}\\
 &\leq M\sum_n\widetilde p_n E^{\mathcal D}_{a,\alpha}(n,b)+C_{a,b,S}\\
 &\leq M\big[\mathcal E+C_{a,\rho}(q_L-\mu)_+\big]+C_{a,b,S}.
 \end{aligned}
\]
Dividing by $L^2$ gives
\begin{equation}
 \frac{E^{\mathcal D}_{a,\alpha}(N,L)}{L^2}
 \leq\frac{M}{L^2}\big[\mathcal E+C_{a,\rho}(q_L-\mu)_+\big]
       +\frac{C_{a,b,S}}{L^2}.
 \label{eq:global-density-estimate}
\end{equation}
Since $b$ and the occupation list are fixed while $L\to\infty$,
the last term in \eqref{eq:global-density-estimate} vanishes.
Using the limits in \eqref{eq:required-occupation} and taking the
limsup along the arbitrary canonical sequence
proves \eqref{eq:correction}.

Finally, if the statistics parameter varies with $\alpha_k\to\alpha$,
the same box proportions and rounding construction apply.
Estimates \eqref{eq:corrected-proportions}, \eqref{eq:rounding-bound}
and \eqref{eq:rounding-energy} remain valid with the same constants. By
\cref{lem:finite-continuity}, the mean energy evaluated at $\alpha_k$
converges to that evaluated at $\alpha$:
\[
 \frac1J\sum_{j=1}^J E^{\mathcal D}_{a,\alpha_k}(n_j,b)
 \longrightarrow
 \frac1J\sum_{j=1}^J E^{\mathcal D}_{a,\alpha}(n_j,b).
\]
Applying \eqref{eq:global-density-estimate} with statistics
parameter $\alpha_k$ and taking the limsup along $L_k\to\infty$,
$N_k/L_k^2\to\rho$ gives the varying-parameter assertion.
\end{proof}

\section{Proof of the main theorem and consequences}\label{sec:thermo}

We now prove \cref{thm:main} by comparing the Dirichlet limsup
with the Neumann liminf at fixed hard-core radius and varying
statistics parameter. Once the common limit is established, density
correction, scaling and monotonicity give joint continuity and
convergence along varying hard-core radii. The consequences for
ideal anyons follow in \cref{sec:consequences}.

\subsection{Existence, boundary independence and joint continuity}
\label{sec:proof-main}

\begin{proof}[Proof of Theorem~\ref{thm:main}]
Fix $a\geq0$ and $\rho>0$ satisfying \eqref{eq:density-range}.
By the evenness and periodicity in \eqref{eq:scaling-symmetry},
we first restrict the statistics parameter to $[0,1]$.
Let $\alpha_k\in[0,1]$ with $\alpha_k\to\alpha$, let
$L_k\to\infty$, and suppose that $N_k/L_k^2\to\rho$. Put
\[
 \ell=\liminf_{k\to\infty}
 \frac{E^{\mathcal N}_{a,\alpha_k}(N_k,L_k)}{L_k^2}.
\]
The uniform trial-state bound \eqref{eq:linear-upper} implies that
$\ell$ is finite, since $N_k\leq P_{L_k}$ for large $k$.
Pass to a subsequence realizing this liminf. In the case
$a=0$, $\alpha=0$, the free bosonic Dirichlet energy
$2\pi^2N/L^2$ gives $\overline e_{0,0}(\rho)=0$, so that
$\overline e_{0,0}(\rho)\leq\ell$ by nonnegativity.
In all other cases, the following argument proves the same
comparison at the limiting parameters $a,\alpha,\rho$.

\emph{Step 1: local Neumann bounds and control of the occupations.}
Fix a sufficiently large $b$ and partition $Q_{L_k}$ exactly into
$M_k=\lceil L_k/b\rceil^2$ squares of side
$b_k=L_k/\lceil L_k/b\rceil\leq b$, so that
$b_k\to b$ and $L_k^2/M_k=b_k^2\to b^2$.
The Neumann bracketing inequality \eqref{eq:bracket} gives an
occupation vector $(n_{k,p})_{p=1}^{M_k}$ with total $N_k$ such that
\[
 \sum_{p=1}^{M_k} E^{\mathcal N}_{a,\alpha_k}(n_{k,p},b_k)
 \leq E^{\mathcal N}_{a,\alpha_k}(N_k,L_k).
\]
By enlarging each local square from $b_k$ to $b$ using
\eqref{eq:dilation-monotonicity}, the local energies do not
increase. Hence
\begin{equation}
 \sum_{p=1}^{M_k} E^{\mathcal N}_{a,\alpha_k}(n_{k,p},b)
 \leq E^{\mathcal N}_{a,\alpha_k}(N_k,L_k),\qquad
 \frac{N_k}{M_k}=\frac{N_k}{L_k^2}b_k^2\longrightarrow\rho b^2.
 \label{eq:occupation-vector}
\end{equation}
In order to apply finite-particle continuity as $\alpha_k\to\alpha$,
we must reduce to finitely many local occupations at fixed $b$.
For positive hard-core radii this follows from packing, whereas
for ideal anyons with $\alpha>0$ it follows from the quadratic
energy lower bound.

For $a>0$, any feasible configuration in $Q_b$ of $n$ particles
gives $n$ disjoint disks of radius $a/2$ contained in a square of
side $b+a$. Consequently,
\begin{equation}
 n\,\frac{\pi a^2}{4}\leq(b+a)^2
 \quad\text{if }\Omega_a(n,b)\ne\varnothing.
 \label{eq:packing}
\end{equation}
In particular, at fixed $a,b$, the occupations in
\eqref{eq:occupation-vector} are uniformly bounded.

For $a=0$ and $\alpha>0$, the known ideal Neumann bound
\cite[Theorem~2.1]{LundholmSeiringer2018}, scaled to $Q_b$, states
that on compact $K\subset(0,1]$ there are $\kappa_K>0$ and $C_K<\infty$
with
\begin{equation}
 E^{\mathcal N}_{0,\beta}(n,b)\geq
 b^{-2}(\kappa_K n^2-C_Kn),\qquad\beta\in K.
 \label{eq:coercivity}
\end{equation}
Since $\alpha_k\to\alpha>0$ in $[0,1]$, choose such a compact
$K$ containing $\alpha_k$ for all large $k$.
Summing \eqref{eq:coercivity} over the occupation vector and
using $\sum_p n_{k,p}=N_k$ and \eqref{eq:occupation-vector},
we find
\[
 \frac{\kappa_K}{b^2}\sum_p n_{k,p}^2-\frac{C_K}{b^2}N_k
 \leq\sum_p E^{\mathcal N}_{0,\alpha_k}(n_{k,p},b)
 \leq E^{\mathcal N}_{0,\alpha_k}(N_k,L_k).
\]
The last energy is at most $C_*N_k$ by
\eqref{eq:linear-upper} with $a=0$, where $C_*$ is chosen at
the fixed density $\rho$. Rearranging and using
$N_k/M_k\to\rho b^2$ from \eqref{eq:occupation-vector} yields,
for all sufficiently large $k$,
\begin{equation}
 \begin{aligned}
 \frac1{M_k}\sum_p n_{k,p}^2
 &\leq\frac{b^2}{\kappa_K}
       \left(C_*+\frac{C_K}{b^2}\right)\frac{N_k}{M_k}\\
 &\leq\frac{2\rho b^4}{\kappa_K}
        \left(C_*+\frac{C_K}{b^2}\right)
 =:C_{b,\rho,K}.
 \end{aligned}
 \label{eq:moment-bound}
\end{equation}
Thus the second moment of the local occupation numbers is bounded
at fixed $b,\rho,K$, independently of $k$.

We now truncate the occupations at an integer $R\geq1$ (chosen
above the packing bound when $a>0$) by setting
\[
 m_{k,p}=n_{k,p}\mathbf 1_{\{n_{k,p}\leq R\}},\qquad
 \mu_k=\frac1{M_k}\sum_p m_{k,p}.
\]
This replaces boxes whose occupation exceeds $R$ by empty boxes.
The loss in mean occupation is, using \eqref{eq:moment-bound}
when $a=0$,
\[
 \begin{aligned}
 0\leq\frac{N_k}{M_k}-\mu_k
 &=\frac1{M_k}\sum_{n_{k,p}>R}n_{k,p}\\
 &\leq\frac1{RM_k}\sum_p n_{k,p}^2
 \leq\frac{C_{b,\rho,K}}{R}.
 \end{aligned}
\]
For $a>0$, \eqref{eq:packing} implies that there is no loss once
$R$ exceeds $4(b+a)^2/(\pi a^2)$. In both cases we have
\begin{equation}
 0\leq\frac{N_k}{M_k}-\mu_k\leq\varepsilon_b(R),\qquad
 \varepsilon_b(R)\longrightarrow0\quad(R\to\infty).
 \label{eq:truncation}
\end{equation}
Here $a,\rho$ and, in the ideal case, $K$ are fixed:
$\varepsilon_b(R)=C_{b,\rho,K}/R$ for $a=0$ and
$\varepsilon_b(R)=0$ for $a>0$ and $R$ above the packing bound.
Since the removed boxes are replaced by empty ones, nonnegativity
of the local energies and \eqref{eq:occupation-vector} give
\[
 \sum_p E^{\mathcal N}_{a,\alpha_k}(m_{k,p},b)
 \leq\sum_p E^{\mathcal N}_{a,\alpha_k}(n_{k,p},b)
 \leq E^{\mathcal N}_{a,\alpha_k}(N_k,L_k).
\]

All retained occupations now belong to the finite set of feasible
occupations between $0$ and $R$. By \cref{lem:finite-continuity},
the local Neumann energies on this set converge uniformly as
$\alpha_k\to\alpha$. More explicitly, at fixed $b,R$,
\[
 \begin{aligned}
 \frac1{M_k}\sum_p E^{\mathcal N}_{a,\alpha}(m_{k,p},b)
 &\leq\frac{E^{\mathcal N}_{a,\alpha_k}(N_k,L_k)}{M_k}\\
 &\quad+\max_{\substack{1\leq n\leq R\\
                        \Omega_a(n,b)\ne\varnothing}}
 \left|E^{\mathcal N}_{a,\alpha}(n,b)
             -E^{\mathcal N}_{a,\alpha_k}(n,b)\right|.
 \end{aligned}
\]
The maximum tends to zero; occupation zero has no energy difference.
Since, along the chosen subsequence,
\[
 \frac{E^{\mathcal N}_{a,\alpha_k}(N_k,L_k)}{M_k}
 =\frac{E^{\mathcal N}_{a,\alpha_k}(N_k,L_k)}{L_k^2}
    \frac{L_k^2}{M_k}\longrightarrow b^2\ell ,
\]
we conclude that
\begin{equation}
 \limsup_{k\to\infty}\frac1{M_k}
 \sum_p E^{\mathcal N}_{a,\alpha}(m_{k,p},b)\leq b^2\ell .
 \label{eq:local-neumann-limsup}
\end{equation}

\emph{Step 2: Dirichlet comparison and density correction.}
Choose $0<h\leq b/4$. We now apply the boundary comparison
\eqref{eq:boundary} at the limiting statistics parameter $\alpha$
to each of the retained occupations. Since their mean is $\mu_k$,
\begin{equation}
 \begin{aligned}
 \frac1{M_k}\sum_p E^{\mathcal D}_{a,\alpha}(m_{k,p},b+2h)
 &\leq\frac1{M_k}\sum_p E^{\mathcal N}_{a,\alpha}(m_{k,p},b)
         +Ch^{-2}\mu_k .
 \end{aligned}
 \label{eq:local-transfer}
\end{equation}
The resulting Dirichlet boxes have side $b+2h$ and the pitch
needed to separate them is $T=b+2h+2a$. Their required mean
occupation for the target density $\rho$ is $\rho T^2$.
The present mean $\mu_k$ may be smaller, both because of the
box enlargement and because of truncation. Apply
\cref{lem:correction} to the list $(m_{k,p})_{p=1}^{M_k}$ with
box side $b+2h$ and pitch $T$:
\[
 \begin{aligned}
 \overline e_{a,\alpha}(\rho)
 &\leq\frac1{T^2}\left[
 \frac1{M_k}\sum_p E^{\mathcal D}_{a,\alpha}(m_{k,p},b+2h)
 +C_{a,\rho}(\rho T^2-\mu_k)_+\right]\\
 &\leq\frac1{T^2}\left[
 \frac1{M_k}\sum_p E^{\mathcal N}_{a,\alpha}(m_{k,p},b)
 +Ch^{-2}\mu_k+C_{a,\rho}(\rho T^2-\mu_k)_+\right].
 \end{aligned}
\]
The second inequality is \eqref{eq:local-transfer}. Here the
density-correction lemma is applied separately to each fixed
$k$-dependent list: the auxiliary thermodynamic limit in that
lemma is taken before letting $k\to\infty$. Its correction
constant $C_{a,\rho}$ is independent of the list and of the box side.

To estimate the deficit, combine \eqref{eq:truncation} with
$N_k/M_k\to\rho b^2$ from \eqref{eq:occupation-vector}. This gives
\[
 \rho b^2-\varepsilon_b(R)\leq\liminf_{k\to\infty}\mu_k
 \leq\limsup_{k\to\infty}\mu_k\leq\rho b^2 .
\]
Thus $T\geq b$ implies
\begin{equation}
 \begin{aligned}
 \limsup_{k\to\infty}(\rho T^2-\mu_k)_+
 &\leq\rho(T^2-b^2)+\varepsilon_b(R),\\
 \limsup_{k\to\infty}Ch^{-2}\mu_k&\leq C\rho b^2 h^{-2}.
 \end{aligned}
 \label{eq:limiting-deficits}
\end{equation}
Using \eqref{eq:local-neumann-limsup} and \eqref{eq:limiting-deficits},
we obtain
\[
 \overline e_{a,\alpha}(\rho)
 \leq\frac{b^2}{T^2}\ell
 +\frac{C\rho b^2}{T^2h^2}
 +\frac{C_{a,\rho}}{T^2}
       \big[\rho(T^2-b^2)+\varepsilon_b(R)\big].
\]
First let $R\to\infty$ at fixed $b,h$ (the limit $k\to\infty$
has already been taken). We obtain
\begin{equation}
 \overline e_{a,\alpha}(\rho)
 \leq\frac{b^2}{T^2}\ell
 +\frac{C\rho b^2}{T^2h^2}
 +C_{a,\rho}\rho\frac{T^2-b^2}{T^2}.
 \label{eq:thermo-squeeze}
\end{equation}
Finally, take $b\to\infty$ with $h\to\infty$ and $h/b\to0$, keeping
$h\leq b/4$. Since $a$ is fixed, $T/b=1+2(h+a)/b\to1$,
and both error terms in \eqref{eq:thermo-squeeze} tend to zero.
We have proved
\begin{equation}
 \overline e_{a,\alpha}(\rho)
 \leq \liminf_{k\to\infty}
 \frac{E^{\mathcal N}_{a,\alpha_k}(N_k,L_k)}{L_k^2}
 \qquad (\alpha_k\to\alpha).
 \label{eq:joint-lower}
\end{equation}

In particular, taking $\alpha_k=\alpha$ and using
$E^{\mathcal N}\leq E^{\mathcal D}$ proves existence, sequence
independence and boundary independence in \eqref{eq:main-limit}.
Denote the common limit by $e_{a,\alpha}(\rho)$.

\emph{Step 3: thermodynamic convergence and continuity.} For the complementary upper bound along varying $\alpha_k$,
 fix a sufficiently large box $Q_b$ with
 $n_b=\lfloor\rho b^2\rfloor$. Apply \cref{lem:correction} to
 the one-element list $(n_b)$, including its varying-parameter
 assertion. Thus, for arbitrary canonical sequences and
 $\alpha_k\to\alpha$,
\[
 \limsup_{k\to\infty}\frac{E^{\mathcal D}_{a,\alpha_k}(N_k,L_k)}{L_k^2}
 \leq \frac{E^{\mathcal D}_{a,\alpha}(n_b,b)
 +C_{a,\rho}(\rho(b+2a)^2-n_b)_+}{(b+2a)^2}.
\]
As $b\to\infty$, the density correction divided by $(b+2a)^2$
 vanishes and the energy term tends to $e_{a,\alpha}(\rho)$.
 Together with \eqref{eq:joint-lower}, this proves the stronger
 sequential statement
\begin{equation}
 \lim_{k\to\infty}\frac{E^{\mathcal B}_{a,\alpha_k}(N_k,L_k)}{L_k^2}
 =e_{a,\alpha}(\rho),\qquad
 \alpha_k\to\alpha,\quad N_k/L_k^2\to\rho,\quad L_k\to\infty,
 \label{eq:joint-limit}
\end{equation}
for either boundary condition. The proof at $a=0$, $\alpha=0$
 uses only the trivial lower bound already noted and the same
 upper-bound argument.

Continuity in $\alpha$ at fixed $a,\rho$ follows from
 \eqref{eq:joint-limit}: given $\alpha_k\to\alpha$, choose
 finite-volume energies at $\alpha_k$ within $1/k$ of
 $e_{a,\alpha_k}(\rho)$, with lengths tending to infinity and
 densities tending to $\rho$. Equation \eqref{eq:joint-limit}
 gives $e_{a,\alpha_k}(\rho)\to e_{a,\alpha}(\rho)$.
 The symmetry and periodicity in \eqref{eq:scaling-symmetry}
 pass to the limit. In particular, \eqref{eq:joint-limit} holds
 also for real statistics parameters, by folding them into $[0,1]$.

\emph{Step 4: dependence on the density.}
 Fix $a\geq0$ and a compact interval $I$ of admissible positive
 densities. In the triangular-lattice construction preceding
 \cref{lem:correction}, choose a common density margin above
 $\max I$. Thus the constant and the threshold for $b$ in
 \eqref{eq:correction} may be chosen uniformly for target densities
 in $I$ and $\alpha\in[0,1]$.
 For $\rho_1,\rho_2\in I$, take $n_b=\lfloor\rho_1b^2\rfloor$
 and apply \cref{lem:correction} at density $\rho_2$ with the
 one-element list $(n_b)$. Then
\[
 e_{a,\alpha}(\rho_2)\leq
 \frac{E^{\mathcal D}_{a,\alpha}(n_b,b)
       +C_{a,I}\big(\rho_2(b+2a)^2-n_b\big)_+}{(b+2a)^2}.
\]
Letting $b\to\infty$ yields
\begin{equation}
 e_{a,\alpha}(\rho_2)\leq e_{a,\alpha}(\rho_1)
 +C_{a,I}(\rho_2-\rho_1)_+.
 \label{eq:density-continuity}
\end{equation}
 Interchanging the densities in \eqref{eq:density-continuity} proves
 that $e_{a,\alpha}$ is
 nondecreasing and locally Lipschitz in $\rho$, uniformly in
 $\alpha$. Together with continuity in $\alpha$, this proves joint
 continuity in $(\alpha,\rho)$ at fixed $a$.

\emph{Step 5: dependence on the hard-core radius and joint continuity.}
 Monotonicity in $a$ follows from the domain inclusions
 \eqref{eq:common-domain}. By \eqref{eq:scaling-symmetry}
 and the thermodynamic limit, for every $\lambda>0$,
\[
 e_{a,\alpha}(\rho)=\lambda^{-4}
 e_{a/\lambda,\alpha}(\lambda^2\rho).
\]
 Choosing $\lambda=\rho^{-1/2}$ proves
 \eqref{eq:thermodynamic-scaling}. For $a>0$, taking $\lambda=a$
 gives $e_{a,\alpha}(\rho)=a^{-4}e_{1,\alpha}(\rho a^2)$.
 Joint continuity for positive radii thus follows from
 joint continuity in $(\alpha,\rho)$ at radius one.

It remains to treat $a=0$. At fixed $m,L,\alpha$, the support
 condition and the ideal Dirichlet core imply
\begin{equation}
 E^{\mathcal D}_{a,\alpha}(m,L)\downarrow
 E^{\mathcal D}_{0,\alpha}(m,L)\qquad(a\downarrow0).
 \label{eq:finite-core-limit}
\end{equation}
 Indeed, each compactly supported ideal Dirichlet core function
 stays a positive distance from coincidences and is admissible
 for sufficiently small $a$. Taking core approximations gives
 the reverse limiting inequality to monotonicity.

At density one, fix $m\geq1$ and put $T=\sqrt m$, $b_a=T-2a$.
 For sufficiently small $a>0$, repeat $m$-particle hard-core
 Dirichlet trials in squares of side $b_a$ and pitch $T$.
 By \eqref{eq:fill}, the thermodynamic limit along this box-filling
 sequence and scaling,
\[
 e_{a,\alpha}(1)\leq T^{-2}E^{\mathcal D}_{a,\alpha}(m,b_a)
 =\frac{E^{\mathcal D}_{a/b_a,\alpha}(m,1)}{T^2b_a^2}.
\]
 Taking $a\downarrow0$ and using \eqref{eq:finite-core-limit}
 gives
\[
 \limsup_{a\downarrow0}e_{a,\alpha}(1)
 \leq\frac{E^{\mathcal D}_{0,\alpha}(m,1)}{m^2}.
\]
 As $m\to\infty$, the right-hand side tends to $e_{0,\alpha}(1)$
 by scaling and the established thermodynamic limit at $a=0$.
 The opposite inequality follows from monotonicity in $a$.
 Thus $e_{a,\alpha}(1)\downarrow e_{0,\alpha}(1)$ pointwise.
 Since these functions are continuous in $\alpha$, Dini's theorem
 along decreasing radii and monotonicity give uniform convergence
 on $[0,1]$, hence on $\mathbb R$ by periodicity.
 Formula \eqref{eq:thermodynamic-scaling} now proves
 \eqref{eq:uniform-core-limit} and joint continuity at $a=0$:
 if $(a_k,\alpha_k,\rho_k)\to(0,\alpha,\rho)$, with $\rho>0$,
 then $a_k\sqrt{\rho_k}\to0$ and
\[
 e_{a_k,\alpha_k}(\rho_k)
 =\rho_k^2 e_{a_k\sqrt{\rho_k},\alpha_k}(1)
 \longrightarrow\rho^2e_{0,\alpha}(1)=e_{0,\alpha}(\rho).
\]

\emph{Step 6: varying thermodynamic parameters and uniform convergence.}
 Let $a_k\to a$, $\alpha_k\to\alpha$, $L_k\to\infty$ and
 $N_k/L_k^2\to\rho$ as in the theorem. Choose $\delta>0$ small
 enough that $\rho(a+\delta)^2<2/\sqrt3$. For large $k$,
 monotonicity of the finite-volume energies gives
\[
 E^{\mathcal B}_{(a-\delta)_+,\alpha_k}(N_k,L_k)
 \leq E^{\mathcal B}_{a_k,\alpha_k}(N_k,L_k)
 \leq E^{\mathcal B}_{a+\delta,\alpha_k}(N_k,L_k).
\]
 Dividing by $L_k^2$ and applying \eqref{eq:joint-limit} to the
 two fixed radii bounds the liminf and limsup by
 $e_{(a-\delta)_+,\alpha}(\rho)$ and $e_{a+\delta,\alpha}(\rho)$,
 respectively. Joint continuity as $\delta\downarrow0$ proves
 \eqref{eq:main-varying}. The uniform convergence
 \eqref{eq:uniform-thermo} follows by contradiction: otherwise a sequence of statistics parameters,
 reduced by periodicity to $[0,2]$, has a convergent subsequence
 on which \eqref{eq:main-varying} and continuity in $\alpha$
 contradict the failure of uniform convergence. The same holds
 for both boundary conditions since there are only two.
\end{proof}

\subsection{The ideal-anyon coefficient}\label{sec:consequences}
For $q\geq0$, define the lower convex envelope of the ideal Neumann
 energies by
\[
 G_\alpha(q)=\inf_{\substack{\gamma_n\geq0,\ \sum_{n\geq0}\gamma_n=1\\
                            \sum_{n\geq0}n\gamma_n=q}}
              \sum_{n\geq0}\gamma_n E^{\mathcal N}_{0,\alpha}(n,1).
\]
Thus $G_\alpha(q)$ is the infimum of the mean Neumann energy
over probability distributions of integer occupations with
prescribed mean occupation $q$. This quantity gives a complementary finite-volume characterization of
 $c(\alpha)=e_{0,\alpha}(1)$, but is not needed in the proof of the main
 theorem.

\begin{corollary}[Ideal-anyon coefficient]\label{cor:ideal}
The function $c$ is continuous, even and period-two, with
 $c(0)=0$, $c(1)=2\pi$, and $e_{0,\alpha}(\rho)=\rho^2c(\alpha)$.
 For either boundary condition,
\begin{equation}
 \lim_{n\to\infty}\frac{E^{\mathcal B}_{0,\alpha}(n,1)}{n^2}=c(\alpha).
 \label{eq:ideal-coefficient-limit}
\end{equation}
Moreover,
\begin{equation}
 \inf_{m\geq1}\frac{E^{\mathcal D}_{0,\alpha}(m,1)}{m^2}
 =c(\alpha)=\sup_{m\geq1}\frac{G_\alpha(m)}{m^2}.
 \label{eq:ideal-envelope}
\end{equation}
Uniformly in $\alpha\in[0,1]$ and $n\geq1$,
\begin{align}
 0\leq E^{\mathcal D}_{0,\alpha}(n,1)-E^{\mathcal N}_{0,\alpha}(n,1)
 &\leq Cn^{5/3},\label{eq:ideal-rate}\\
 0\leq c(\alpha)-n^{-2}G_\alpha(n)&\leq Cn^{-1/3}.
 \label{eq:envelope-rate}
\end{align}
In particular, $n^{-2}G_\alpha(n)\to c(\alpha)$ uniformly in $\alpha$.
\end{corollary}

\begin{proof}
The limits, continuity and symmetries follow from \cref{thm:main} and
 scaling with $L=\sqrt n$. The bosonic and fermionic endpoints give
 $c(0)=0$ and $c(1)=2\pi$ by the free Laplacian energies (Weyl's law for
 fermions).

\emph{Dirichlet characterization.}
 Repeating $m$-particle Dirichlet trials at density one in disjoint
 squares of side $\sqrt m$, by \eqref{eq:fill} and scaling, gives
\[
 c(\alpha)\leq m^{-1}E^{\mathcal D}_{0,\alpha}(m,\sqrt m)
 =m^{-2}E^{\mathcal D}_{0,\alpha}(m,1).
\]
The opposite inequality after taking the infimum follows from
 \eqref{eq:ideal-coefficient-limit} as $m\to\infty$.

\emph{Boundary rate.}
 By \eqref{eq:boundary}, scaling and the uniform upper bound
 $E^{\mathcal N}_{0,\alpha}(n,1)\leq E^{\mathcal D}_{0,\alpha}(n,1)\leq Cn^2$
 from \cite[Proposition~3.3]{LundholmSeiringer2018},
\[
 \begin{aligned}
 E^{\mathcal D}_{0,\alpha}(n,1)
 &\leq(1+2h)^2\big(E^{\mathcal N}_{0,\alpha}(n,1)+Cnh^{-2}\big),\\
 E^{\mathcal D}_{0,\alpha}(n,1)-E^{\mathcal N}_{0,\alpha}(n,1)
 &\leq C(hn^2+nh^{-2}).
 \end{aligned}
\]
Taking $h=\tfrac14n^{-1/3}$ proves \eqref{eq:ideal-rate}. For positive hard-core radii, the qualitative same-radius comparison
\[
 E^{\mathcal D}_{a,\alpha}(N,L)
 -
 E^{\mathcal N}_{a,\alpha}(N,L)
 =o(L^2)
\]
along thermodynamic sequences follows uniformly in $\alpha$
from \eqref{eq:uniform-thermo}.

\emph{Neumann characterization and rate.}
 The function $G_\alpha$ is finite, nonnegative and convex, hence
 continuous on $(0,\infty)$. Tiling the unit square by $M^2$ squares
 and using \eqref{eq:bracket} gives
\[
 E^{\mathcal N}_{0,\alpha}(n,1)\geq M^4G_\alpha(n/M^2).
\]
For fixed $m\geq1$, take $M=\lfloor\sqrt{n/m}\rfloor$ and let
 $n\to\infty$; by \eqref{eq:ideal-coefficient-limit},
 $c(\alpha)\geq m^{-2}G_\alpha(m)$.
 Conversely, the Dirichlet equality in \eqref{eq:ideal-envelope},
 already proved above, and \eqref{eq:ideal-rate} imply
\[
 E^{\mathcal N}_{0,\alpha}(n,1)\geq c(\alpha)n^2-Cn^{5/3}.
\]
For $\varepsilon>0$, Young's inequality gives
 $Cn^{5/3}\leq\varepsilon n^2+C'\varepsilon^{-5}$. If
 $c(\alpha)\geq\varepsilon$, taking the infimum over the distributions
 of mean $m$ and applying Jensen's inequality yields
\[
 G_\alpha(m)\geq(c(\alpha)-\varepsilon)m^2-C'\varepsilon^{-5}.
\]
If $c(\alpha)<\varepsilon$, use nonnegativity instead. Choosing
 $\varepsilon=m^{-1/3}$ proves \eqref{eq:envelope-rate}, hence the
 Neumann supremum formula in \eqref{eq:ideal-envelope}.
\end{proof}

\section*{Acknowledgments}
A.A. gratefully acknowledges financial support from the Knut and
Alice Wallenberg Foundation through a postdoctoral fellowship.

\section*{Declaration of AI assistance}

During the preparation of this manuscript, ChatGPT (OpenAI)
was used to assist with mathematical exposition, manuscript
organization, literature searches, and the exploration and
critical examination of mathematical arguments.

\bigskip
\noindent
\begin{minipage}{\textwidth}
\small

\textsc{Department of Mathematical Sciences}\\
\textsc{University of Copenhagen}\\
\textsc{2100 Copenhagen, Denmark}

\medskip

\textit{Alireza Ataei:}\quad
\href{mailto:aa@math.ku.dk}{\texttt{aa@math.ku.dk}}
\\[0.4em]
\textit{S{\o}ren Fournais:}\quad
\href{mailto:fournais@math.ku.dk}{\texttt{fournais@math.ku.dk}}
\\[0.4em]
\textit{Jan Philip Solovej:}\quad
\href{mailto:solovej@math.ku.dk}{\texttt{solovej@math.ku.dk}}

\end{minipage}

\end{document}